\documentclass{openjournal}
\usepackage{chngcntr}
\usepackage[utf8]{inputenc}
\usepackage[T1]{fontenc}
\usepackage[english]{babel}
\usepackage{booktabs}
\usepackage{etoolbox}
\apptocmd{\thebibliography}{\interlinepenalty=0\relax}{}{}
\usepackage{graphicx}
\usepackage{textgreek}
\usepackage{amsmath}
\usepackage{amssymb}
\usepackage{xcolor}
\usepackage{hyperref}
\usepackage{orcidlink}
\definecolor{linkcolor}{rgb}{0.0,0.3,0.5}
\hypersetup{unicode,colorlinks=true,linkcolor=linkcolor,
    citecolor=linkcolor,filecolor=linkcolor,urlcolor=linkcolor}
\begin{document}

\title{Cross-Correlating Lyman-$\alpha$ Absorption and FRB Dispersion at Cosmic Noon --- Complementary Tracers of the IGM}

\makeatletter

\renewcommand{\frontmatter@title@below}{%
    \vspace*{-0.2cm}%
}

\makeatother

\author{Kito Liao}
\email{kl4180@nyu.edu}
\affiliation{Center for Cosmology and Particle Physics, Department of Physics, New York University, New York, NY, 10003, USA}

\author{Kentaro Nagamine\orcidlink{0000-0001-7457-8487}}
\email{kn@astro-osaka.jp}
\affiliation{Theoretical Astrophysics, Department of Earth and Space Science, The University of Osaka, 1-1 Machikaneyama, Toyonaka, Osaka 560-0043, Japan}
\affiliation{Theoretical Joint Research, Forefront Research Center, Graduate School of Science, The University of Osaka, Toyonaka, Osaka 560-0043, Japan}
\affiliation{Kavli IPMU (WPI), UTIAS, The University of Tokyo, Kashiwa, Chiba 277-8583, Japan}
\affiliation{Department of Physics \& Astronomy, University of Nevada, Las Vegas, 4505 S. Maryland Pkwy, Las Vegas, NV 89154-4002, USA}
\affiliation{Nevada Center for Astrophysics, University of Nevada, Las Vegas, 4505 S. Maryland Pkwy, Las Vegas, NV 89154-4002, USA}

\author{Yuri Oku\orcidlink{0000-0002-5712-6865}}
\email{oku@astro-osaka.jp}
\affiliation{Theoretical Astrophysics, Department of Earth and Space Science, The University of Osaka, 1-1 Machikaneyama, Toyonaka, Osaka 560-0043, Japan}

\author{Daisuke Nagai\orcidlink{0000-0002-6766-5942}}
\email{daisuke.nagai@yale.edu}
\affiliation{Department of Astronomy, Yale University, New Haven, CT 06520, USA}
\affiliation{Department of Physics, Yale University, New Haven, CT 06520, USA}

\author{Benjamin Horowitz\orcidlink{0000-0001-7832-5372}}
\email{horowitz.ben@gmail.com}
\affiliation{Kavli IPMU (WPI), UTIAS, The University of Tokyo, Kashiwa, Chiba 277-8583, Japan}
\affiliation{Center for Data-Driven Discovery, Kavli IPMU (WPI), UTIAS, The University of Tokyo, Kashiwa, Chiba 277-8583, Japan}
\affiliation{Lawrence Berkeley National Lab, 1 Cyclotron Road, Berkeley, CA 94720, USA}

\begin{abstract}

The Ly$\alpha$ forest absorption and fast radio burst (FRB) dispersion measure (DM) provide complementary probes of the cosmic baryon distribution, tracing neutral hydrogen and ionized gas, respectively. Using the CROCODILE cosmological hydrodynamical simulations at $z=2.213$, we construct matched Ly$\alpha$ absorption and FRB DM fields for the \textit{Fiducial}, \textit{NoFBNoBH}, and \textit{CROCODILE-Jet} models at three grid resolutions. After characterizing their individual statistical properties, we investigate the projected Ly$\alpha$ absorption -- FRB DM cross-correlation, $r(k_\perp)$, and its three-dimensional counterpart, $r^{\rm 3D}(k_\perp,k_\parallel)$. The two tracers are strongly coherent on large scales and progressively decorrelate toward smaller scales, more rapidly along the line of sight, consistent with redshift-space distortions and the different thermal and ionization responses of the two tracers. 
%
%
The clearest feedback signature appears in the projected electron auto-power spectrum, which DM directly traces. Relative to \textit{Fiducial}, \textit{NoFBNoBH} suppresses electron clustering by $\sim$15--25\% at $k_\perp \lesssim 2\,h\,{\rm Mpc^{-1}}$, whereas \textit{CROCODILE-Jet} leaves large scales nearly unchanged but suppresses clustering by $\sim$25--40\% at $k_\perp \sim 3$--$8\,h\,{\rm Mpc^{-1}}$, consistent with jet-driven redistribution of ionized gas into a smoother, more extended configuration. These trends are qualitatively robust between our two highest resolutions. 
The model dependence of the Ly$\alpha$--DM correlation is modest in the transmitted-flux decrement but more pronounced when the optical depth $\tau$ is used directly, partly because of high-optical-depth absorbers. Notably, jet feedback slightly enhances the flux-based coherence at small transverse scales while reducing the $\tau$-based coherence. The response of the cross-correlation to feedback therefore depends on which absorption regime the Ly$\alpha$ estimator emphasizes. Our results highlight FRB DM statistics, and their correlation with the Ly$\alpha$ forest, as promising probes of feedback-driven baryon redistribution at cosmic noon.

\end{abstract}


\maketitle

\section{Introduction}
Most cosmic baryons reside outside galaxies, in the diffuse circumgalactic medium (CGM) and intergalactic medium (IGM). At \(z\sim2\)--3, so-called cosmic noon, near the peak of cosmic star formation and black-hole activity, gas both fuels galaxy growth and absorbs the energy, momentum, and metals injected by stellar and AGN feedback \citep{Fukugita_1998,2012ApJ...759...23S}. Yet cosmological simulations that reproduce similar galaxy populations can predict different baryon distributions, reflecting large uncertainties in how feedback transports gas \citep{2020NatRP...2...42V,Villaescusa_Navarro_2021}. These differences propagate into predictions for the matter distribution and for observables of diffuse gas \citep{2011MNRAS.415.3649V}. 
Combining cosmic probes with distinct responses to the same underlying baryonic structure, therefore, offers a direct way to isolate and constrain feedback physics.

The Lyman-$\alpha$ (Ly$\alpha$) forest is one of the most mature probes.
Absorption by neutral hydrogen in the ionized IGM traces the
density, temperature, and velocity structure of the cosmic web along
quasar sight-lines \citep{1998ARA&A..36..267R,2016ARA&A..54..313M}, and
modern cosmological surveys have moved beyond individual spectra to statistical and
tomographic mapping methods: most recently, DESI is measuring the forest over millions of
sight-lines \citep{Abdul_Karim_2025,casas2025validationdesidr2lyalpha}, providing sparse
sight-lines in enormous numbers for statistical cosmology studies. Dense tomographic surveys using ordinary faint star-forming galaxies as back-lights, reconstruct the three-dimensional absorption field on $\sim$Mpc scales \citep{2018yCat..22370031L}.

Fast radio bursts (FRBs) provide a complementary observable. The dispersion measure (DM) of each burst is the
integral of the free-electron density along the line of sight \citep{2003ApJ...598L..79I,Inoue:2003ga,2007Sci...318..777L}, and since the IGM at
these redshifts is highly ionized, DM is a nearly unbiased linear probe
of the total gas column. Localized bursts have used this property to complete the census
of low-redshift baryons \citep{2020Natur.581..391M}, and
cross-correlations of DM with foreground large-scale structure have been detected at $z\lesssim1$ \citep{2021ApJ...922...42R,9th9-qc51}, establishing the DM field as a
statistical probe of the baryon distribution. 
Recent work from the CHIME/FRB Collaboration \citep{TheCHIMEFRB:2026nji} presented thousands of cataloged bursts,
with localizations reaching $z\gtrsim1$, and
next-generation instruments forecast to deliver order-of-magnitude
larger samples.
FRB samples are advancing toward the redshifts where the Ly$\alpha$ forest is observed. The two survey results are thus maturing
toward the same cosmic epoch: upcoming Ly$\alpha$ tomographic
surveys such as Subaru PFS \citep{2022arXiv220614908G} are now mapping the three-dimensional
absorption field at $z\simeq2.2$--2.7, while FRB samples grow deeper
and larger with each catalog. A cross-correlation of the two fields at cosmic noon may therefore become feasible with upcoming observational advances.

The paper is organized as follows:  
We first describe the CROCODILE simulations and the
construction of the Ly$\alpha$ absorption and FRB DM fields in Sec~\ref{sec:data_preparartion}.
In Sec~\ref{sec:SP}, statistical properties are then examined individually through the FRB DM probability distribution
function (PDF) and two-dimensional power spectrum,
followed by the Ly$\alpha$ transmitted-flux PDF and
one-dimensional flux power spectrum in velocity space,
including its dimensionless representation,
$kP_{\rm 1D}(k)/\pi$.
The central analysis focuses on the projected Ly$\alpha$--DM
cross-correlation coefficient, $r(k_\perp)$, and its
anisotropic three-dimensional counterpart,
$r^{\rm 3D}(k_\perp,k_\parallel)$ in Sec~\ref{sec:cross_corr}.
We further examine the sensitivity to different astrophysical feedback prescriptions in Sec.~\ref{sec:AstroFeedback}, focusing on the direct-optical-depth cross-correlation, its model-dependent response and decomposition, and the associated changes in electron clustering. Finally, we discuss the physical implications, numerical limitations, and prospects for future investigations in Sec.~\ref{sec:discussion}.

\section{Simulation Data Preparation}
\label{sec:data_preparartion}
\subsection{Cosmological Simulation}
We construct the Ly$\alpha$ optical-depth field and FRB dispersion from matched grid products generated from the CROCODILE\footnote{https://sites.google.com/view/crocodilesimulation/} hydrodynamical simulation snapshot at $z=2.213$, 
corresponding to the epoch near cosmic noon, when cosmic star-formation activity approaches its peak, and the IGM is extensively probed by Ly$\alpha$ forest observations. 
The CROCODILE simulations are performed with the \textsc{GADGET4-OSAKA} code \citep{Romano_2022,2022ApJS..262....9O,2024ApJ...975..183O}, a modified version of the public \textsc{GADGET-4} \citep{Springel_2021} that solves gravity with a TreePM scheme and hydrodynamics with a pressure--energy formulation of smoothed-particle hydrodynamics (SPH) \citep{1977MNRAS.181..375G,1992ARA&A..30..543M,Rosswog:2009sr,2010ARA&A..48..391S}.

The original CROCODILE runs considered here evolve
a periodic cosmological volume of side length
$L_{\rm box}=100\,h^{-1}\,{\rm cMpc}$,
containing $1024^3$ dark-matter and gas particles, respectively.
The initial particle masses are
$m_{\rm DM}=6.74\times10^7\,h^{-1}M_\odot$
and $m_{\rm gas}=1.26\times10^7\,h^{-1}M_\odot$,
respectively.
Initial conditions are generated at $z_{\rm ini}=39$
using \textsc{MUSIC2-monofonIC}
\citep{2020ascl.soft08024H}, employing third-order
Lagrangian perturbation theory.
The adopted cosmological parameters are
$(\Omega_m,\Omega_b,\Omega_\Lambda,h,n_s) =
(0.3099,\,0.0489,\,0.6901,\,0.6774,\,0.9682).$

In addition to gravitational and hydrodynamical evolution,
the simulations incorporate radiative cooling,
photoionization heating, star formation, chemical
enrichment via CELib package \citep{2017AJ....153...85S}, and stellar and AGN feedback.
Radiative cooling and photoheating are calculated using
the \textsc{Grackle} library \citep{Smith_2016},
with a spatially uniform ultraviolet background.
The galaxy-formation model includes a metallicity-dependent
stellar initial mass function, mechanical supernova
feedback, galactic winds, and black-hole accretion
and feedback prescriptions.
These processes influence the spatial distribution,
temperature, and ionization state of gas within
galaxies, the CGM, and the IGM.
Further details of the numerical implementation and
subgrid physics are presented in
\citet{2024ApJ...975..183O}.

In this work, we consider three simulation runs:
\textit{CROCODILE \textit{Fiducial}}, \textit{\textit{NoFBNoBH}},
and \textit{CROCODILE-Jet}.
These three runs share identical initial conditions,
allowing the influence of the combined feedback
prescriptions to be examined at fixed cosmology.
The original \textit{Fiducial} run incorporates the full
stellar and AGN feedback prescriptions, whereas
\textit{NoFBNoBH} disables supernova and AGN feedback
together with black-hole seeding.
We additionally consider the updated \textit{CROCODILE-Jet} model, a pilot implementation within the broader
\textit{CROCODILE-2} model family (Oku et al., in preparation),
which extends the original framework with revised
stellar and black-hole feedback prescriptions.
Notable developments include a hybrid thermal--kinetic
AGN feedback model in which the feedback mode
depends on the black-hole accretion state, in contrast to the single-mode thermal feedback model in \textit{CROCODILE \textit{Fiducial}}. 
A thermal quasar feedback model is used at a high accretion state ($f_{\rm edd} > 0.02$; so-called quasar mode), and a kinetic jet mode is activated at a low accretion state, which launches a jet at $4800\,{\rm km}\,{\rm s}^{-1}$ with a momentum loading factor of 50 (so-called radio mode).
The black hole accretion rate is calculated using the torque-limited accretion model \citep{2011MNRAS.415.1027H, 2013ApJ...770....5A, 2015ApJ...800..127A, 2017MNRAS.464.2840A} with a suppression factor considering regulation by stellar feedback \citep{2022MNRAS.510..630H,2023MNRAS.520..722B,2023MNRAS.519.3154H,2023MNRAS.520.5394W}, whereas the Bondi accretion model with an angular momentum limiter \citep{2015MNRAS.450.1937C,2015MNRAS.454.1038R,2015MNRAS.446..521S} was used in \textit{CROCODILE \textit{Fiducial}}.
The subgrid model parameters of \textit{CROCODILE-Jet} are calibrated against the cluster X-ray gas fraction data compiled by \citet{2023MNRAS.526.6103K}.
These modifications provide an alternative treatment
of the processes regulating gas heating, accretion,
and redistribution within and around galaxies.

The three simulations provide a basis
for investigating the predicted Ly$\alpha$ forest
and FRB dispersion statistics under different
galaxy-formation and feedback prescriptions.
We examine their individual predictions and
cross-correlation properties, without assuming
that differences between the original CROCODILE
runs and \textit{CROCODILE-Jet} can be attributed to any
single physical mechanism.

In the following analysis, we use uniform three-dimensional Cartesian meshes generated from each snapshot,
spanning the full periodic box of comoving side length $L_{\rm box}=100\,h^{-1}\,\mathrm{cMpc}$, covering the entire simulation box at $256^3$, $512^3$, and $1024^3$ grid resolutions, corresponding to voxel sizes of approximately $391$, $195$, and $98\,h^{-1}\mathrm{ckpc}$, respectively. The gas particles are assigned to the voxels using the SPH kernel weight.

\subsection{Lyman-alpha forest and FRB DM construction}

The construction of the Ly$\alpha$ optical-depth field begins with
the neutral hydrogen number density, evaluated in each gas cell as
\(
n_{\rm HI}
=
x_{\rm HI} X_{\rm H}\rho_{\rm gas}/m_p,
\)
where $x_{\rm HI}$ is the neutral hydrogen fraction computed by
the non-equilibrium chemistry network, and
$X_{\rm H}=1-Y_{\rm He}-Z$ is the hydrogen mass fraction,
with $Y_{\rm He}$ and $Z$ denoting the helium and metal mass
fractions, respectively.
The optical depth along a sightline follows the standard construction in \citet{1998MNRAS.301..478T,1996ApJ...457L..51H}:
\begin{equation}
    \tau_{{\rm Ly}\alpha}(v_0)
    =
    \frac{\pi e^{2} f_\alpha \lambda_\alpha}{m_e c}
    \int n_{\rm HI}(x)\,
    \phi\!\left[v_0 - v_{\rm H}(x) - v_\parallel(x);\, b(x)\right]
    {\rm d}x,
    \label{eq:tau}
\end{equation}
where $f_\alpha$ and $\lambda_\alpha$ are the oscillator strength and rest
wavelength of the transition, $v_{\rm H}$ is the Hubble flow,
$v_\parallel$ is the line-of-sight peculiar velocity, and $\phi$ is the
line profile with Doppler parameter $b=\sqrt{2k_{\rm B}T/m_{\rm H}}$,
normalized to $\int\phi\,{\rm d}v=1$, also known as thermal broadening, which distributes each gas element's absorption over a finite range of velocities. The temperature thus sets the
thermal width of each absorber, while $v_\parallel$ displaces absorption
in redshift space; setting $v_\parallel=0$ yields the real-space field.
Optical-depth grids are computed independently along the three Cartesian
axes, $\tau_x$, $\tau_y$, $\tau_z$, in both real and redshift space, and are averaged over the three axes. The corresponding transmitted Ly$\alpha$ flux can be summarized schematically as
\begin{equation}
    \left\{\rho_{\rm gas},x_{\rm HI},T,v_{\parallel}\right\}
    \longrightarrow
    \tau_{\rm Ly\alpha}
    \longrightarrow
    F = \exp(-\tau_{\rm Ly\alpha}).
\end{equation}

The FRB dispersion measure is the free-electron column along the line of sight, adopted from the standard definition \citep{2003ApJ...598L..79I,Inoue:2003ga}: 
\begin{equation}
    {\rm DM} = \int \frac{n_e}{1+z}\,{\rm d}\ell,
    \label{eq:dm_def}
\end{equation}
where $\ell$ is proper distance and the $(1+z)^{-1}$ factor converts to the observed frame. The free-electron number density in each cell is
\begin{equation}
    n_e = \chi_e\,\frac{(1-Z)\,\rho_{\rm gas}}{m_p},
\end{equation}
where $\chi_e$ is the electron abundance of the primordial chemistry
network, normalized per proton mass of the primordial component as with
$x_{\rm HI}$ above; it accounts for the ionization states of both
hydrogen and helium.
For a single snapshot at fixed redshift, the calculation of FRB DM reduces to a sum over the cells intersected by a sight-line,
\begin{equation}
    {\rm DM}
    = \frac{1}{1+z}\sum_i n_{e,i}\,\Delta \ell_{i},
\end{equation}
with $\Delta \ell=a\,\Delta x/h$ the proper cell length. Integrating through the full box depth along each Cartesian axis yields two-dimensional DM maps of $N_{\rm grid}^{2}$ pixels per axis.

\begin{figure}[t]
    \centering
    \includegraphics[width=\linewidth]{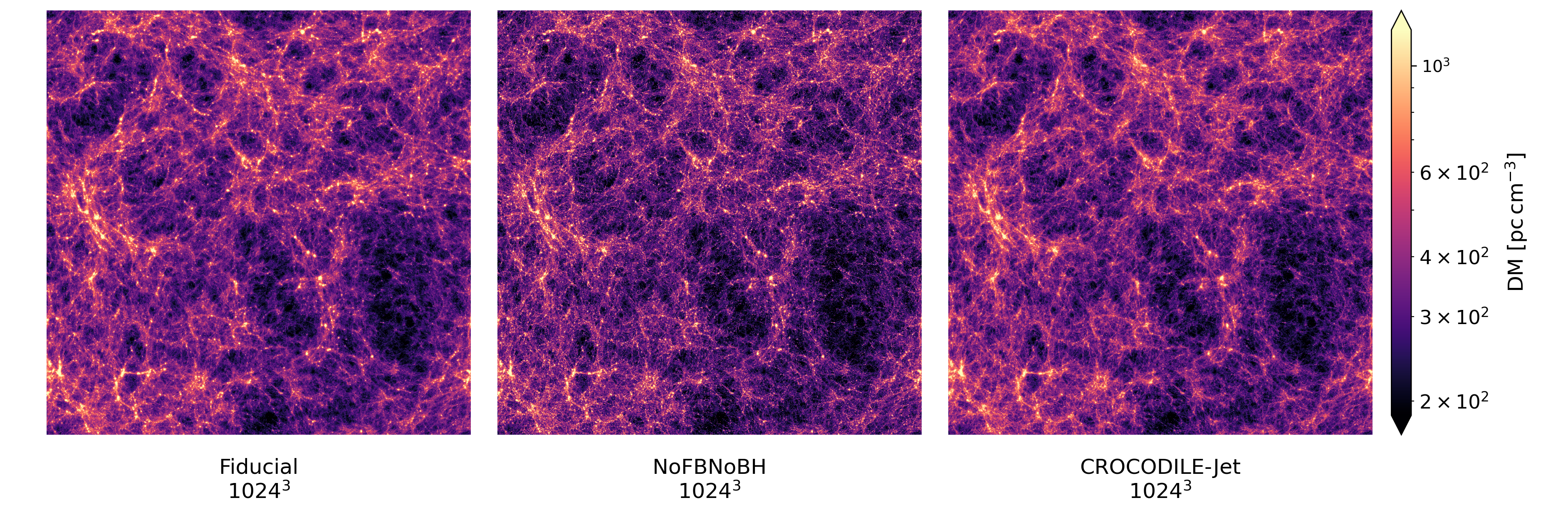}

    \vspace{0.5em}

    \includegraphics[width=\linewidth]{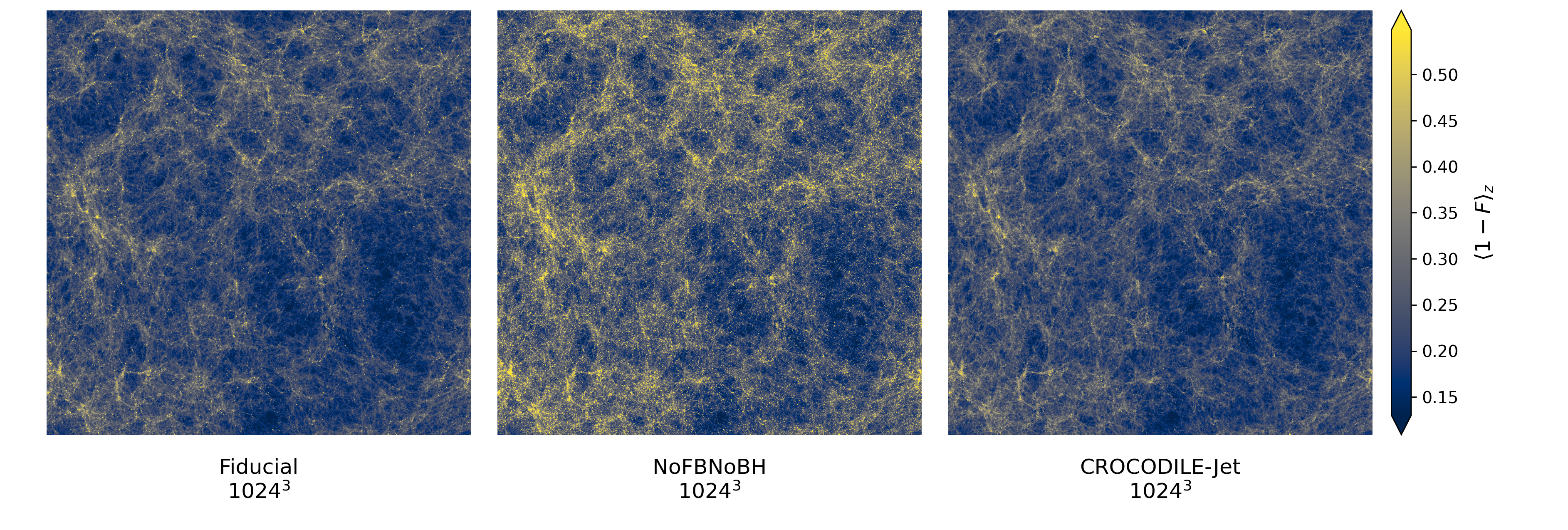}

    \caption{
    Projected FRB dispersion measure (DM) and Ly$\alpha$
    absorption fields at $z=2.213$ for the CROCODILE
    \textit{Fiducial}, \textit{NoFBNoBH}, and \textit{CROCODILE-Jet} runs at
    $1024^3$ grid resolution.
    \textit{Top:} Rest-frame dispersion measure, obtained by integrating
    the free-electron density through the full $100\,h^{-1}\,{\rm cMpc}$
    box along the $z$-axis.
    \textit{Bottom:} Mean Ly$\alpha$ absorption
    $\langle 1-F\rangle_z$ along the same axis, computed from the
    redshift-space optical depth.
    }
    \label{fig:projected_maps}
\end{figure}

We show the two projected fields: rest-frame FRB DM and mean Ly$\alpha$ absorption at grid resolution $1024^{3}$ in Figure~\ref{fig:projected_maps}, where the correlation between the two maps is clearly visible.

\section{DM, Lyman-alpha forest statistical properties}
\label{sec:SP}

\subsection{Dispersion-Measure (DM) Field Statistics}
\label{sec:dm_methods}
To characterize the one-point statistics of the projected dispersion-measure field, we construct the probability distribution function (PDF) of the complete line-of-sight DM values in real space. For an $N^3$ simulation grid, projection along the $z$-axis produces an $N\times N$ DM map
\[
    {\rm DM}_{ij}
    =
    \sum_{k=0}^{N-1}
    \Delta {\rm DM}_{ijk},
\]
so that each projected pixel corresponds to one complete sight-line through
the simulation volume. Each sight-line is treated as an equally weighted
sample. Using a common set of linearly spaced DM bins for all simulations
and resolutions, the empirical PDF in bin $r$ is estimated as
\begin{equation}
    {\rm PDF}_r
    =
    \frac{C_r}
    {N_{\rm LOS}\,\Delta D_{\rm bin}},
\end{equation}
where $C_r$ is the number of projected sight-lines falling within the bin,
$N_{\rm LOS}=N^2$ is the total number of sight-lines, and
$\Delta D_{\rm bin}$ is the bin width. The PDF is normalized such that
\(
    \sum_r {\rm PDF}_r\,\Delta D_{\rm bin}=1.
\)

We also characterize the spatial statistics of the same projected DM field through its isotropically averaged two-dimensional power spectrum $P_{\rm DM}^{2{\rm D}}$. With the mean DM subtracted from the projected map,
\(
    D_{ij}
    =
    {\rm DM}_{ij}-\overline{\rm DM},
\)
the zero Fourier mode is removed while the field retains its
dimensional units of ${\rm pc\,cm^{-3}}$. For a square projected map of side
length $L$ and resolution $N\times N$, the discrete Fourier transform is
\begin{equation}
    F_{mn}
    =
    \sum_{i=0}^{N-1}\sum_{j=0}^{N-1}
    D_{ij}
    \exp\left[
        -2\pi i
        \left(
        \frac{mi}{N}+\frac{nj}{N}
        \right)
    \right].
\end{equation}
The corresponding continuous Fourier amplitude is approximated as
\[
    \widetilde D(\mathbf{k}_{mn})
    \simeq
    \left(\frac{L}{N}\right)^2 F_{mn},
\]
and the dimensional 2D power of each Fourier mode is
\begin{equation}
    P_{\rm DM}^{2{\rm D}}(\mathbf{k}_{mn})
    =
    \frac{|\widetilde D(\mathbf{k}_{mn})|^2}{L^2}
    =
    \frac{L^2}{N^4}|F_{mn}|^2,
\end{equation}
where the Fourier wavevector is defined by
\(
    k_x=\frac{2\pi}{L}q_m,
    k_y=\frac{2\pi}{L}q_n,
    k=\sqrt{k_x^2+k_y^2}.
\)
After excluding the $k=0$ mode, the remaining Fourier modes are grouped
into logarithmic annuli in $k$. The isotropically averaged power in a bin $b$
is then
\begin{equation}
    P_{\rm DM}^{2{\rm D}}(k_b)
    =
    \frac{1}{N_b}
    \sum_{\mathbf{k}\in b}
    P_{\rm DM}^{2{\rm D}}(\mathbf{k}),
\end{equation}
where $N_b$ is the number of Fourier modes in the bin.

\begin{figure*}[h!]
    \centering 
    \includegraphics[width=\textwidth]{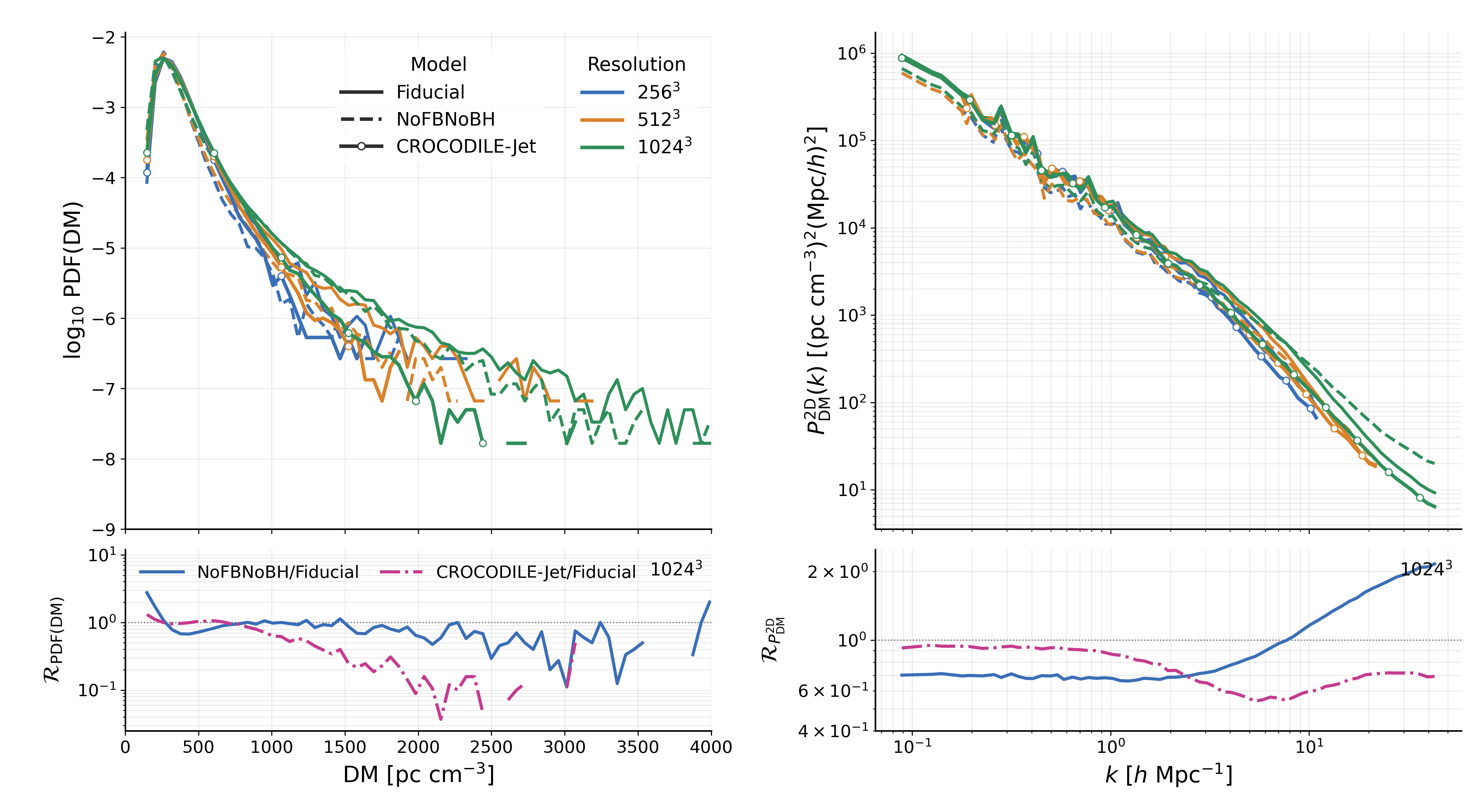}
    \caption{
FRB dispersion-measure (DM) statistics at $z=2.213$
for the CROCODILE \textit{Fiducial}, \textit{NoFBNoBH}, and \textit{CROCODILE-Jet}
runs at grid resolutions of $256^3$, $512^3$, and $1024^3$.
\textit{Top left:} Probability distribution function (PDF)
of the projected DM field.
\textit{Top right:} Two-dimensional DM power spectrum,
$P_{\rm DM}^{2{\rm D}}(k)$.
\textit{Bottom left:} DM PDF ratios,
$\mathcal{R}_{\rm PDF}({\rm DM})$.
\textit{Bottom right:} Two-dimensional power-spectrum ratios,
$\mathcal{R}_{P_{\rm DM}^{2{\rm D}}}(k)$.
The lower panels show results at $1024^3$ only,
comparing \textit{NoFBNoBH}/\textit{Fiducial} (blue solid) and
\textit{CROCODILE-Jet}/\textit{Fiducial} (magenta dash-dotted).
The horizontal dotted lines indicate unity.
}
    \label{fig:dm_stats}
\end{figure*}

With these two statistical descriptions, we have a PDF that describes how the DM is distributed across sight-lines, and $P_{\rm DM}^{2{\rm D}}$ shows how the DM field varies spatially as a function of scale. 
As shown in Figure~\ref{fig:dm_stats}, the three
CROCODILE models exhibit similar DM distributions
across all grid resolutions, with PDF peaks around
$250$--$300\,{\rm pc\,cm^{-3}}$. Differences become
more apparent toward the high-DM tail, suggesting
that the feedback prescriptions primarily affect
the occurrence of relatively rare, electron-rich
sight-lines. The \textit{Fiducial} model generally produces
a more extended high-DM tail than \textit{NoFBNoBH},
whereas \textit{CROCODILE-Jet} exhibits fewer extreme
electron columns relative to the original \textit{Fiducial}
model. The corresponding two-dimensional DM power spectra
decrease steeply with increasing wavenumber, suggesting that the projected electron-column fluctuations are
dominated by larger spatial scales. 

While the three models
exhibit broadly similar spectral shapes, differences in
power amplitude become apparent across a wide range of
wavenumbers, particularly toward smaller scales.
To quantify these differences, the lower panels
of Figure~\ref{fig:dm_stats} present the ratio 
of the PDFs $\mathcal{R}_{\rm PDF}({\rm DM})$, and two-dimensional power spectra  $\mathcal{R}_{P_{\rm DM}^{2{\rm D}}}(k)$  
at the highest grid resolution, $1024^3$, using the \textit{Fiducial} model as the common reference.
The PDF ratios $\mathcal{R}_{\rm PDF}({\rm DM})$ confirm that the three models remain relatively similar near the peak of the
distribution, while their differences become
progressively more pronounced toward higher DM.
In particular, the \textit{CROCODILE-Jet}-to-\textit{Fiducial} ratio
decreases below unity in the high-DM regime,
indicating a reduced abundance of electron-rich
sightlines. The large fluctuations in the extreme
tails should nevertheless be interpreted cautiously,
as these regions contain relatively few sightlines.

More pronounced and systematic differences appear
in the $\mathcal{R}_{P_{\rm DM}^{2{\rm D}}}(k)$.
Relative to \textit{Fiducial}, \textit{NoFBNoBH} exhibits suppressed
power across large and intermediate scales, with
$P_{\rm NoFB}^{2{\rm D}}/P_{\rm Fid}^{2{\rm D}}
\sim 0.65$--$0.7$ over a broad wavenumber range.
The ratio subsequently increases toward smaller
scales, crossing unity around
$k\sim 7$--$10\,h\,{\rm Mpc}^{-1}$ and reaching
approximately $2$ at the largest sampled wavenumbers.
\textit{CROCODILE-Jet} also exhibits suppressed power relative
to \textit{Fiducial}, with the ratio decreasing from
approximately $0.9$ on large scales to
$\sim 0.5$--$0.6$ at intermediate wavenumbers,
before partially recovering toward smaller scales.
These distinct scale-dependent trends suggest that
the different galaxy-formation prescriptions modify
the spatial distribution of electrons rather than
producing a uniform change in clustering amplitude.
The behavior at the largest wavenumbers remains
sensitive to the finite grid resolution.

\subsection{Ly\texorpdfstring{$\alpha$}{a} Flux Statistics}
\label{sec:lya_methods}
 
We characterize the Ly{$\alpha$} through two complementary one-dimensional
statistics: the transmitted-flux probability distribution function (PDF) and
the one-dimensional flux power spectrum $P_{\rm 1D}(k)$.  Both are computed
directly from the optical-depth skewers output by the CROCODILE pipeline
along lines of sight through the simulation volume.

To account for uncertainties in the amplitude of the ultraviolet background, which primarily sets the overall hydrogen photo-ionization rate and hence the mean Ly{$\alpha$} transmission, we first rescale the optical depths to match the observed mean flux at $z=2.213$.
Following standard practice, we apply a global multiplicative rescaling to the optical depth before computing any flux statistics.  The rescaled transmission is defined as
\(
  F_i = \exp\!\left(-A\,\tau_i\right),
  \label{eq:flux_rescale}
\)
where the index $i$ runs over all pixels in all skewers and $A$ is a single
dimensionless scalar determined per simulation run.
We calibrate $A$ against the empirical effective optical depth of
\citet{becker2013refined}, where the standard rescaling of the mean flux follows
\begin{equation}
  \langle F \rangle_{\rm Becker}(z)
  = \exp\!\Bigl[-0.751\,\Bigl(\tfrac{1+z}{4.5}\Bigr)^{2.90}+0.132\Bigr].
\end{equation}
At redshift $z = 2.213$ this gives
$\langle F \rangle_{\rm Becker} \approx 0.860$. 
The scaling factor $A$ is the unique root of
\[
  g(A) \;\equiv\;
  \frac{1}{N}\sum_{i=1}^{N} \exp(-A\,\tau_i)
  \;-\; \langle F \rangle_{\rm Becker}(z)
  \;=\; 0,
\]
where $N = n_{\rm skewers} \times n_{\rm pix}$ is the total number of pixels
pooled across all skewers in the redshift snapshot. $g(A)$ is smooth
and strictly monotonically decreasing in $A$; more absorption results in
less transmitted flux.
 
In the pipeline, we solve $A$ with a two-stage Newton--Raphson scheme.
First, we tabulate $\langle\exp(-A\tau)\rangle$ on a coarse grid of trial values $A$ using a pre-computed histogram of the $\tau$ distribution, which
provides an inexpensive initial guess $A_0$.  Second, we refine $A_0$ to
high precision using Newton iterations on the full pooled pixel array,
with the exact analytic derivative
\[
  g'(A) = -\frac{1}{N}\sum_{i=1}^{N}\tau_i\,\exp(-A\,\tau_i).
\]
\subsubsection{Flux Probability Distribution Function and 1D Flux Power Spectrum}

We construct the flux probability distribution function (PDF) from all flux pixels in all sight-lines. After applying the mean-flux normalization, the transmitted flux in each pixel is
\[
F=\exp(-A\tau).
\]

All flux values are pooled and binned uniformly over $0\leq F\leq1$. For flux bin $i$, the empirical PDF is
\begin{equation}
    {\rm PDF}(F_i)
    =
    \frac{N_i}
    {N_{\rm pix}\,\Delta F},
\end{equation}
where $N_i$ is the number of pixels in the bin, $N_{\rm pix}=N^3$ is the total number of flux pixels, and $\Delta F$ is the bin width. The distribution is normalized such that
\[
    \sum_i {\rm PDF}(F_i)\,\Delta F = 1.
\]

To quantify the spatial fluctuations of the Ly$\alpha$ transmission field along individual sight-lines, we also compute the one-dimensional flux power spectrum. After applying the mean-flux rescaling, we define the fractional flux fluctuation in velocity units using the Hubble-flow mapping:
\(
    \frac{dv}{dx}
    =
    \frac{aH(z)}{h},
\)
as
\begin{equation}
    \delta_F(v) = \frac{F(v)}{\langle F\rangle}-1,
\end{equation}
with $\langle F\rangle=F_{\rm Becker}(z)$,
each sight-line spans a total velocity length of
$L_v \approx 10{,}264\,{\rm km\,s^{-1}}$,
with a pixel spacing of $\Delta v=L_v/N$,
corresponding to approximately $40$, $20$, and
$10\,{\rm km\,s^{-1}}$ for the $256^3$, $512^3$,
and $1024^3$ grids, respectively.
Thus, increasing the grid resolution allows progressively
finer sampling of the Ly$\alpha$ forest structure
over the same velocity interval.

For each of the $N^2$ sightlines, we compute the one-dimensional discrete Fourier transform
\begin{equation}
    \widetilde{\delta}_F(k)
    =
    {\rm FFT}[\delta_F(v)],
\end{equation}
and estimate the dimensional 1D power through normalization:
\(
P_{\rm 1D}
\sim
\frac{\Delta v^2}{N\Delta v}|\widetilde{\delta}_F(k)|^2
=
\frac{\Delta v}{N}|\widetilde{\delta}_F(k)|^2.
\)
Therefore for each sightline $s$, the dimensional one-dimensional flux power is
estimated as
\begin{equation}
    P_{\rm 1D}^{(s)}(k_n)
    =
    \frac{\Delta v}{N}
    \left|
    \widetilde{\delta}_{F}^{(s)}(k_n)
    \right|^2,
\end{equation}
where the discrete Fourier modes are
\(
    k_n=\frac{2\pi n}{L_v}.
\)
An $N^3$ simulation contains $N^2$ independent $z$-directed sightlines. At each Fourier mode, the power is averaged over all sightlines,
\(
    \overline{P}_{\rm 1D}(k_n)
    =
    \frac{1}{N^2}
    \sum_{s=1}^{N^2}
    P_{\rm 1D}^{(s)}(k_n).
\)
The sightline-averaged spectrum is then grouped into logarithmic
wavenumber bins. For a bin $b$ containing $N_b$ discrete Fourier modes,
we define
\begin{equation}
    P_{\rm 1D}(k_b)
    =
    \frac{1}{N_b}
    \sum_{n\in b}
    \overline{P}_{\rm 1D}(k_n),
\end{equation}
where $k_b$ denotes the representative wavenumber of the bin.
Here we present the dimensionless flux-power amplitude
\(
    \frac{k_b P_{\rm 1D}(k_b)}{\pi}
\)
on a logarithmic scale, which characterizes the scale dependence of Ly$\alpha$ flux fluctuations along the line of sight, with low $k$ probing large-scale variations and high $k$ probing progressively smaller-scale structure.

\begin{figure*}[h!]
    \centering
    \includegraphics[width=\textwidth]{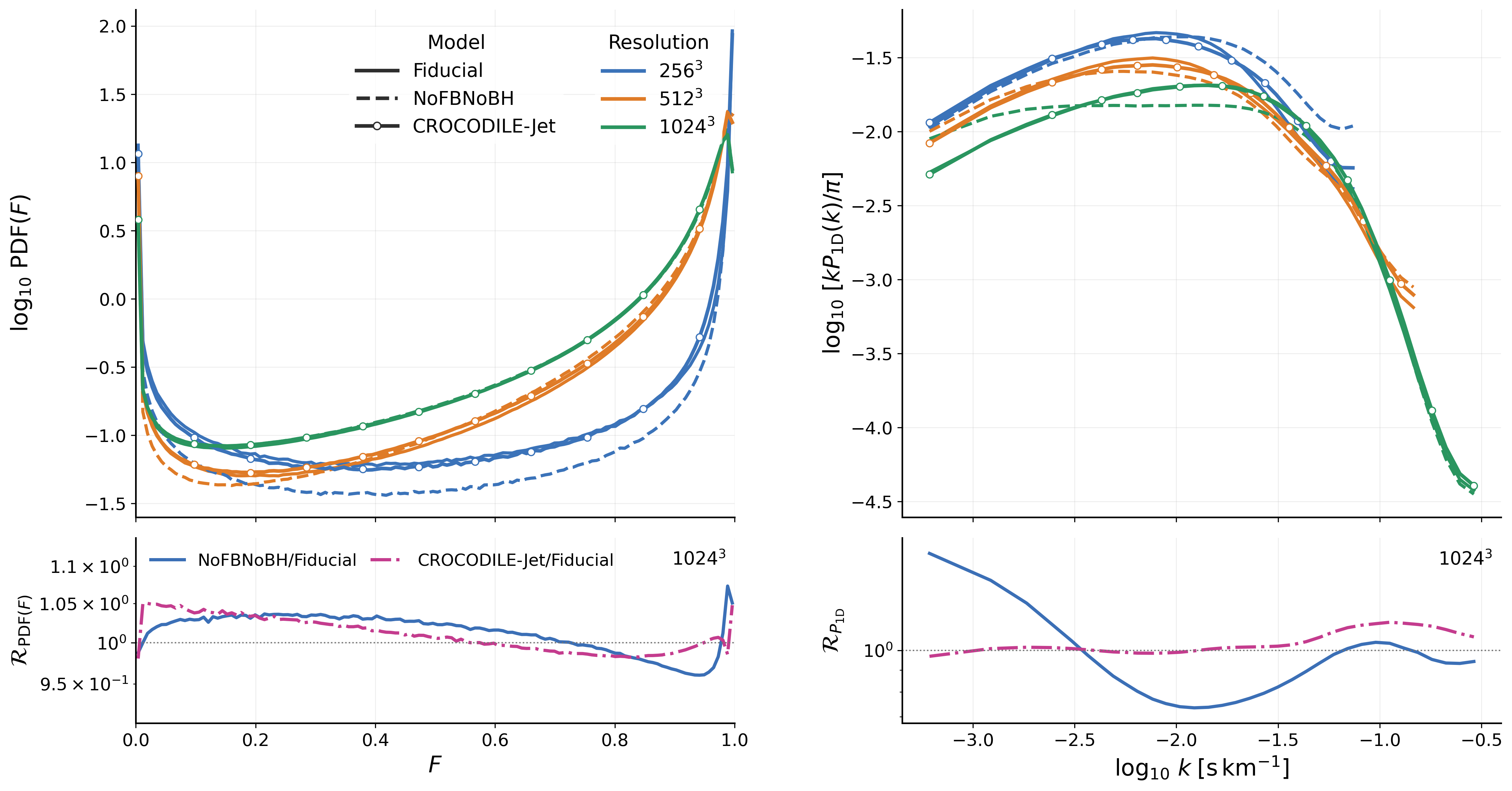}
    \caption{
Ly$\alpha$ transmitted-flux statistics at $z=2.213$
for the CROCODILE \textit{Fiducial}, \textit{NoFBNoBH}, and \textit{CROCODILE-Jet}
runs at grid resolutions of $256^3$, $512^3$, and $1024^3$,
with optical depths rescaled to match the observed mean
transmission $\langle F\rangle=0.860$.
\textit{Top left:} Transmitted-flux probability distribution
function (PDF).
\textit{Top right:} Dimensionless one-dimensional flux
power spectrum, $kP_{\rm 1D}(k)/\pi$, in velocity space.
\textit{Bottom left:} Flux PDF ratios,
$\mathcal{R}_{\rm PDF}(F)$.
\textit{Bottom right:} One-dimensional flux power-spectrum
ratios, $\mathcal{R}_{P_{\rm 1D}}(k)$.
The lower panels show results at $1024^3$ only, comparing 
\textit{NoFBNoBH}/\textit{Fiducial} (blue solid) and
\textit{CROCODILE-Jet}/\textit{Fiducial} (magenta dash-dotted).
The horizontal dotted lines indicate unity.}
\label{fig:flux_stats}
\end{figure*}

In Figure~\ref{fig:flux_stats}, the Ly$\alpha$ flux PDF
exhibits a pronounced grid-resolution dependence.
Coarser grids produce more strongly bimodal distributions,
with enhanced probabilities near $F\simeq0$ and $F\simeq1$,
whereas increasing resolution progressively populates
the intermediate-transmission regime. This reflects
differences in the resolved gas and absorption structure,
although the resolution-dependent optical-depth rescaling
factor also contributes to the final PDF shape.
At fixed resolution, differences among the feedback models
are comparatively small.
The $1024^3$ PDF ratios,
$\mathcal{R}_{\rm PDF}(F)$, shown in the lower-left panel
with \textit{Fiducial} model as the common reference, remain within
approximately $5\%$ of unity over most of the
transmission range. This indicates that the three
models produce similar one-point absorption statistics
after normalization to the same mean flux.

The dimensionless one-dimensional flux power spectrum,
$kP_{\rm 1D}(k)/\pi$, provides complementary information
about the spatial organization of transmission fluctuations
along the line of sight. The spectra exhibit grid-resolution dependence, particularly toward higher
wavenumbers, indicating that the small-scale flux structure
is not fully converged. The $1024^3$ power-spectrum ratios,
$\mathcal{R}_{P_{\rm 1D}}(k)$, reveal more pronounced
model differences than the flux PDFs. Relative to \textit{Fiducial}, \textit{NoFBNoBH} exhibits enhanced power
on the largest scales, but suppressed power at intermediate
wavenumbers, with the ratio reaching approximately
$0.65$--$0.7$ around
$k\sim10^{-2}\,{\rm s\,km^{-1}}$, before returning
toward unity at higher $k$.
In contrast, \textit{CROCODILE-Jet} remains close to \textit{Fiducial}
over most of the measured range, with a modest
enhancement of approximately $10$--$15\%$ toward
higher wavenumbers.
Changes in the galaxy-formation and baryonic physics prescriptions can modify the
line-of-sight clustering of Ly$\alpha$ absorption without substantially altering its one-point distribution.
The differences near the fundamental box mode and the grid-resolution limit should nevertheless be interpreted cautiously.

\subsubsection{Comparison with Observed \texorpdfstring{$P_{\rm 1D}$}{P1D} Measurements}
\label{subsec:p1d_obs}

Having characterized the resolution and feedback dependence of the
simulated flux power spectrum, we now test the pipeline against
observations.

We compare our Becker-normalized $P_{\rm 1D}(k)$ at
$z = 2.213$ with published measurements in the nearest redshift bin
($z = 2.2$). Earlier survey results
comprise the BOSS DR9 measurement of \citet[hereafter
PD13]{PalanqueDelabrouille2013} and the high-resolution measurement of
\citet[hereafter W18]{Walther2018}, which together cover
$10^{-3} \lesssim k \lesssim 0.4\,{\rm s\,km^{-1}}$. The most recent survey results comprise the eBOSS DR14 measurement of \citet{Chabanier2019}, the DESI
Early Data Release measurements \citep{Ravoux2023, Karacayli2024}, and
the DESI DR1 measurements obtained with the FFT
\citep{Ravoux2025} and optimal quadratic \citep{Karacayli2025}
estimators. 
For each observational dataset, we retain only band powers with signal-to-noise ratio
\(
\mathrm{S/N} \equiv \frac{P_{\rm 1D}(k)}{\sigma_{P_{\rm 1D}}(k)} > 2,
\)
thereby restricting the comparison to statistically significant measurements. For the DESI DR1 power spectrum, this criterion excludes the highest-wavenumber bins ($k \gtrsim 0.035\,{\rm s\,km^{-1}}$), where the measurement uncertainties become comparable to or exceed the signal itself.

\begin{figure*}[h]
    \centering
    \includegraphics[width=\textwidth]{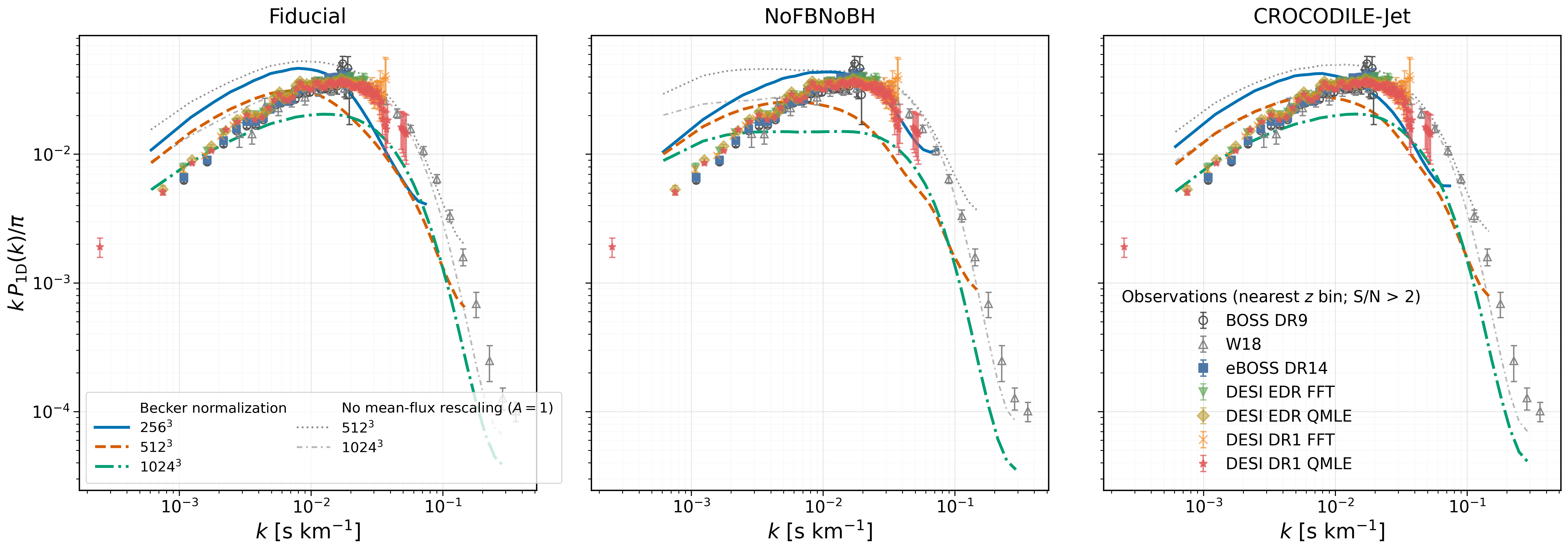}
    \caption{Dimensionless Ly$\alpha$ flux power spectrum $k\,P_{\rm 1D}(k)/\pi$ at $z = 2.213$ for the CROCODILE \textit{Fiducial}, \textit{NoFBNoBH} and \textit{CROCODILE-Jet} runs at $256^3$ (solid), $512^3$ (dashed), and
$1024^3$ (dot-dashed) grid resolution, rescaled to the mean flux of
\citet{becker2013refined}, compared with observational measurements in the
nearest redshift bin ($z = 2.2$). Open gray symbols show the datasets
used in \citet{Nagamine_2021}: BOSS DR9 \citep[PD13;][]{PalanqueDelabrouille2013}
and the high-resolution compilation of \citet[W18;][]{Walther2018}.
Filled colored symbols show subsequent measurements: eBOSS DR14
\citep{Chabanier2019}, DESI EDR \citep{Ravoux2023,Karacayli2024}, and
DESI DR1 \citep{Ravoux2025,Karacayli2025}. Observational bins are
restricted to ${\rm S/N} > 2$, following the survey analyses. In each panel, thin gray dotted and dot-dashed lines show the $512^3$ and
$1024^3$ spectra without mean-flux rescaling ($A = 1$); the
vertical offset between each gray line and its rescaled counterpart
visualizes the resolution-dependent rescaling amplitude discussed in the previous section. 
Both resolutions reproduce the
observations near the peak of the power
($k \simeq 0.005$--$0.02\,{\rm s\,km^{-1}}$), while the coarser grids
overpredict the large-scale amplitude through the mean-flux
normalization constraint; the suppression relative to W18 at
$k \gtrsim 0.05\,{\rm s\,km^{-1}}$ reflects the grid resolution rather
than the thermal state of the IGM.}
\label{fig:p1d_obs}
\end{figure*}

In Figure~\ref{fig:p1d_obs}, CROCODILE Ly$\alpha$ flux power spectra broadly reproduce the observed amplitude and shape around the main power maximum, $k\simeq 0.005$--$0.02\,{\rm s\,km^{-1}}$, for all three physical models, similarly to results presented in \citet{Nagamine_2021}. 
Comparing the spectra before and after Becker mean-flux normalization, without rescaling ($A=1$), the simulated spectra show better agreement with observations at relatively high wavenumbers ($k\gtrsim 0.03 \,{\rm s\,km^{-1}}$), but tend to over-predict the power at $k\lesssim 0.01 \,{\rm s\,km^{-1}}$. Applying the Becker mean-flux normalization reduces the overall power amplitude, improving agreement at low and intermediate wavenumbers while producing a more pronounced deficit at high $k$, particularly for $k\gtrsim 0.05 \,{\rm s\,km^{-1}}$. 

At the largest scales, the coarser grids show somewhat enhanced power, partly associated with the resolution-dependent optical-depth rescaling required to match the observed mean flux. At $k\gtrsim0.05\,{\rm s\,km^{-1}}$, the simulated spectra fall increasingly below the high-resolution measurements, with a strong dependence on grid resolution. 
Meanwhile, the \textit{Fiducial}, \textit{NoFBNoBH}, and \textit{CROCODILE-Jet} runs exhibit only modest differences around the main power maximum, indicating that the flux power spectrum is comparatively insensitive to the feedback variations considered here once the mean transmission is fixed.

\subsection{\texorpdfstring{Ly$\alpha$}{Lya}\,\texorpdfstring{$\times$}{x}\,DM
  Cross-Correlation}
\label{sec:cross_corr}
 
\subsubsection{Cross-Correlation}
\label{sec:rk_def}

To quantify the scale-dependent spatial correspondence between the
projected Ly$\alpha$ absorption and dispersion-measure (DM) fields, we
construct matched two-dimensional maps in the plane perpendicular to
the line of sight. For each transverse position $(x,y)$, we define the
projected Ly$\alpha$ flux decrement as
\(
D_{\mathrm{Ly}\alpha}^{\rm proj}(x,y)
=
1-\left\langle F(x,y,z)\right\rangle_z,
\)
where $F=\exp(-A\tau)$ is the mean-flux-rescaled transmission
defined above.

We form the fractional projected fluctuations:
\begin{equation}
\delta_{\mathrm{Ly}\alpha}^{\rm proj}(x,y)
=
\frac{
D_{\mathrm{Ly}\alpha}^{\rm proj}(x,y)
-\overline{D}_{\mathrm{Ly}\alpha}^{\rm proj}
}{
\overline{D}_{\mathrm{Ly}\alpha}^{\rm proj}
},
\qquad
\delta_{\rm DM}^{\rm proj}(x,y)
=
\frac{
{\rm DM}(x,y)-\overline{\rm DM}
}{
\overline{\rm DM}
}.
\end{equation}
The mean subtraction removes the zero mode and isolates the relative
spatial fluctuations of each projected field.

Following the
two-dimensional Fourier convention introduced above, we compute:
\begin{equation}
\widetilde{\delta}_{\mathrm{Ly}\alpha}^{\rm proj}
(\mathbf{k}_{\perp})
=
{\rm FFT}_{2{\rm D}}
\left[
\delta_{\mathrm{Ly}\alpha}^{\rm proj}(x,y)
\right],
\qquad
\widetilde{\delta}_{\rm DM}^{\rm proj}
(\mathbf{k}_{\perp})
=
{\rm FFT}_{2{\rm D}}
\left[
\delta_{\rm DM}^{\rm proj}(x,y)
\right],
\end{equation}
where
\[
\mathbf{k}_{\perp}=(k_x,k_y),
\qquad
k_{\perp}=|\mathbf{k}_{\perp}|
=\sqrt{k_x^2+k_y^2}.
\]

For each Fourier mode, we form the cross- and auto-power contributions,
\begin{equation}
P_{\mathrm{Ly}\alpha\times{\rm DM}}^{\rm proj}
(\mathbf{k}_{\perp})
=
{\rm Re}
\left[
\widetilde{\delta}_{\mathrm{Ly}\alpha}^{\rm proj}
(\mathbf{k}_{\perp})
\widetilde{\delta}_{\rm DM}^{\rm proj\,*}
(\mathbf{k}_{\perp})
\right],
\end{equation}
and
\begin{equation}
P_{\mathrm{Ly}\alpha}^{\rm proj}
(\mathbf{k}_{\perp})
=
\left|
\widetilde{\delta}_{\mathrm{Ly}\alpha}^{\rm proj}
(\mathbf{k}_{\perp})
\right|^2,
\qquad
P_{\rm DM}^{\rm proj}
(\mathbf{k}_{\perp})
=
\left|
\widetilde{\delta}_{\rm DM}^{\rm proj}
(\mathbf{k}_{\perp})
\right|^2.
\end{equation}

The two-dimensional Fourier modes are binned by their transverse
wavenumber
\(
k_{\perp},
\)
using logarithmically spaced bins. Within each bin $b$, we combine the
cross- and auto-power contributions to define the scale-dependent
cross-correlation coefficient,
\begin{equation}
r(k_{\perp})
=
\frac{
\displaystyle
\sum_{\mathbf{k}_{\perp}\in b}
P_{\mathrm{Ly}\alpha\times{\rm DM}}^{\rm proj}
(\mathbf{k}_{\perp})
}{
\sqrt{
\left[
\displaystyle
\sum_{\mathbf{k}_{\perp}\in b}
P_{\mathrm{Ly}\alpha}^{\rm proj}
(\mathbf{k}_{\perp})
\right]
\left[
\displaystyle
\sum_{\mathbf{k}_{\perp}\in b}
P_{\rm DM}^{\rm proj}
(\mathbf{k}_{\perp})
\right]
}
}.
\label{eq:2d-cross}
\end{equation}

As a stability test, the uncertainty on $r(k_\perp)$ is estimated using a leave-one-chunk-out
jackknife over the Fourier modes contributing to each $k_\perp$ bin.
The modes in each bin are divided into up to 64 subsets, and
$r(k_\perp)$ is recomputed after omitting each subset in turn. The
jackknife uncertainty is then
\[
\sigma_{\rm JK}(k_\perp)
=
\left[
\frac{N_{\rm JK}-1}{N_{\rm JK}}
\sum_{i=1}^{N_{\rm JK}}
\left(
r_i(k_\perp)-\overline{r}(k_\perp)
\right)^2
\right]^{1/2},
\]
where $r_i(k_\perp)$ is the leave-one-subset-out estimate and
$\overline{r}(k_\perp)$ is their mean. These subsets are defined in
Fourier space rather than as spatial subvolumes.

\begin{figure}[h]
    \centering
    \includegraphics[height=0.25\textheight]{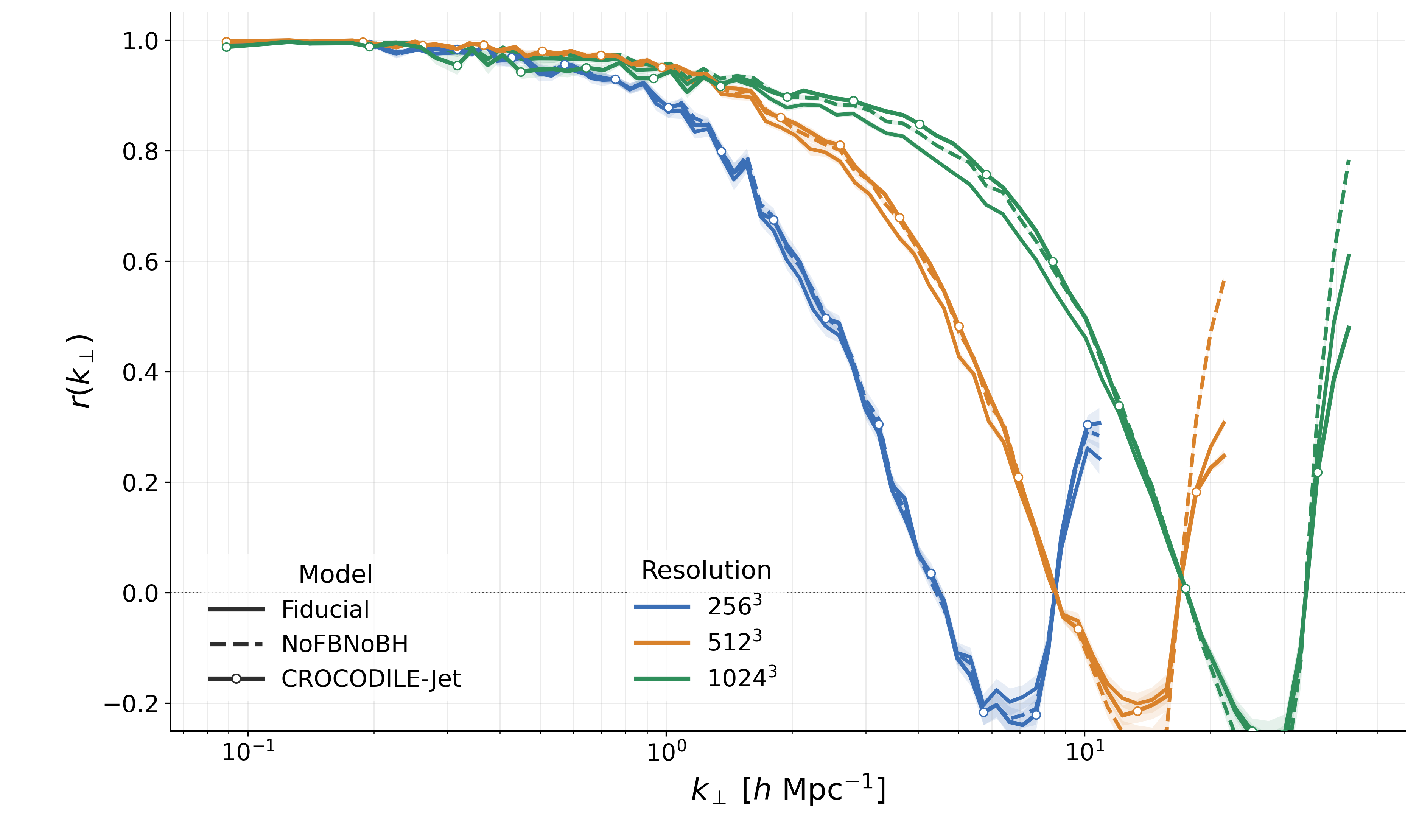}
    \caption{
    Cross-correlation coefficient
    $r(k_\perp)$
    at $z = 2.213$ for the \textit{Fiducial}, \textit{NoFBNoBH} and \textit{CROCODILE-Jet} runs
    at $256^3$, $512^3$, and $1024^3$, with
    optical depths rescaled to the standard normalization mean flux.
    Shaded bands show jackknife uncertainties (64 subvolumes).
    }
    \label{fig:rk}
\end{figure}

In Figure~\ref{fig:rk}, we present $r(k_\perp)$, for the \textit{Fiducial},
\textit{NoFBNoBH}, and \textit{CROCODILE-Jet} runs at the three numerical resolutions.
On large scales, all models exhibit a strong positive correlation,
with $r(k_\perp)\simeq 1$ at
$k_\perp\lesssim {\cal O}(1)\,h\,{\rm Mpc}^{-1}$.
The close agreement between the different feedback prescriptions and
resolutions in this regime indicates that the projected Ly$\alpha$
absorption and free-electron column density trace essentially the same
large-scale structures. This behavior is expected because both
observables ultimately respond to the underlying matter distribution,
whose large-scale morphology is only weakly affected by the detailed
small-scale baryonic physics.

Toward larger $k_\perp$, the correlation coefficient gradually
decreases, indicating a loss of spatial coherence between the two
projected tracers on increasingly nonlinear scales. Such a reduction
is qualitatively expected because the two observables weight the gas
very differently. The DM field traces the integrated free-electron
column density, whereas Ly$\alpha$ absorption depends on the neutral
hydrogen distribution and is additionally sensitive to the thermal
and ionization state of the gas, peculiar velocities, and the
nonlinear mapping between optical depth and transmitted flux.
Consequently, the two fields need not remain spatially coincident once
small-scale gas structure becomes important.

The detailed scale at which this decorrelation occurs, however, shows
a strong dependence on grid resolution. In the native fields,
the correlation crosses zero at progressively larger wavenumbers as the
resolution is increased from $256^3$ to $512^3$ and $1024^3$.
We define the zero-crossing scale, $k_0$, as the first transverse wavenumber at which $r(k_\perp)$ crosses zero, as
summarized in Appendix Table~\ref{tab:kzero-resolution}. 
The mean-flux-rescaled \textit{Fiducial} model gives
\[
k_0 \simeq
4.51,\ 8.48,\ 17.51\ h\,{\rm Mpc}^{-1}
\]
for the three resolutions, respectively. Very similar values are found
for \textit{NoFBNoBH} and \textit{CROCODILE-Jet}. These scales closely follow the numerical
resolution scale $k_{\rm Nyq}/2=\pi N_{\rm eff}/(2L)$, which takes the
values
\[
k_{\rm Nyq}/2 \simeq
4.02,\ 8.04,\ 16.08\ h\,{\rm Mpc}^{-1}.
\]
Thus, doubling the spatial resolution approximately doubles the
wavenumber of the apparent zero crossing. The near-proportional
tracking of $k_0$ with the grid scale strongly suggests that the
crossing is not a converged physical scale associated with feedback or
with a characteristic separation between neutral and ionized gas.
This interpretation is reinforced by the weak dependence of $k_0$ on
the adopted feedback model. At $512^3$, for example, the rescaled
\textit{Fiducial}, \textit{NoFBNoBH}, and \textit{CROCODILE-Jet} models give
$k_0=8.48$, $8.55$, and $8.55\,h\,{\rm Mpc}^{-1}$, respectively,
while at $1024^3$ the corresponding values are
$17.51$, $17.52$, and $17.58\,h\,{\rm Mpc}^{-1}$. These
model-to-model differences are much smaller than the factor of $\sim 2$ shift produced by changing the numerical
resolution. The apparent zero-crossing scale is therefore dominated by
numerical resolution rather than by the baryonic prescription.

The comparison between the native and mean-flux-rescaled fields leads
to the same conclusion. Removing the normalization of the optical
depth changes the measured zero crossing only slightly. For the
\textit{Fiducial} model, for example, $k_0$ changes from
$4.34$ to $4.51\,h\,{\rm Mpc}^{-1}$ at $256^3$, while the
differences become still smaller at the two higher resolutions. Thus,
although mean-flux rescaling changes the Ly$\alpha$ field through the
nonlinear transformation $F=\exp(-A\tau)$, it is not responsible for
the strong resolution dependence of the small-scale cross-correlation.

The block-averaging tests provide an additional diagnostic of the
origin of this behavior. When the Ly$\alpha$ and DM fields are first
computed at higher resolution and subsequently block-averaged to a
coarser grid, no zero crossing is generally found within the axial
Nyquist range of the degraded field. In particular, the
$512\rightarrow256$, $512\rightarrow128$,
$1024\rightarrow256$, and $1024\rightarrow128$ fields remain
positively correlated throughout the resolved Fourier range. For the
$1024\rightarrow512$ case, a sign change appears only for some models
in the incompletely sampled corner-mode region beyond the axial
Nyquist frequency and is therefore not interpreted physically.

This result shows that the behavior of the native low-resolution runs
cannot be explained simply by the pixel resolution of the final
projected map. Rather, the resolution at which the gas and optical
depth are represented before constructing the Ly$\alpha$ observable
is important. In particular, the Ly$\alpha$ transmission is a
nonlinear function of optical depth, so resolving small-scale optical-depth structure before averaging is
not equivalent to constructing the transmission from an already
coarse-grained field. 
The block-averaging experiment therefore shows that unresolved
small-scale structure entering the nonlinear Ly$\alpha$ mapping, rather
than the final map sampling alone, contributes substantially to the
apparent loss of coherence in the native coarse-resolution runs.
The negative excursions and high-$k_\perp$ upturns in 
Figure~\ref{fig:rk} are strongly resolution dependent.
Across all models, the first zero crossing occurs at
$k_\perp/k_{\rm Nyq}=0.527$--$0.561$, while the
apparent positive recovery occurs at
$1.047$--$1.059$, beyond the one-axis Nyquist limit.
In this regime, Fourier annuli are incomplete and
sample predominantly diagonal modes of the
$(k_x,k_y)$ grid. Excluding these modes eliminates
the positive upturn, indicating that it is not a
resolved isotropic signal. The preceding negative
correlation also tracks the grid scale and therefore
cannot yet be assigned a converged physical origin.

Taken together, these tests separate a robust physical result from a
numerically sensitive one. The strong large-scale coherence between
projected Ly$\alpha$ absorption and DM is stable across both baryonic prescriptions, astrophysical feedback
models, and numerical resolutions, while the gradual loss of coherence
toward nonlinear scales is qualitatively expected from the different
gas phases traced by the two observables. By contrast, the precise
zero-crossing scale and the high-$k_\perp$ anticorrelation are not
numerically converged and should not be interpreted as characteristic
feedback scales. Any feedback-dependent differences in
$r(k_\perp)$ must therefore be assessed only over the range of
wavenumbers for which the result is sufficiently converged with
resolution.

\subsubsection{Two-Dimensional Decomposition}
\label{sec:rk3d_results}
 
The previous discussion of $r(k_\perp)$ removes all spatial information
along the line of sight. A more informative question is: How does the coherence of the two probes depend separately on transverse scale and line-of-sight scale? An additional
measurement of the anisotropic three-dimensional cross-correlation between
the Ly$\alpha$ absorption and FRB DM before projection is presented in this section.

We extend the same cross-correlation construction to the full
three-dimensional fields before projection. We denote the corresponding
fractional fluctuations as
$\delta_{\mathrm{Ly}\alpha}^{\rm 3D}(\mathbf{x})$ and
$\delta_e^{\rm 3D}(\mathbf{x})$, with
$\mathbf{x}=(x,y,z)$. Unlike the projected fields used in Section ~\ref{sec:rk_def}, these
quantities retain the full line-of-sight dependence.
Their three-dimensional Fourier modes are described by
$\mathbf{k}=(k_x,k_y,k_z)$, which we decompose into the transverse and
line-of-sight components
$k_\perp=\sqrt{k_x^2+k_y^2}$ and
$k_\parallel=|k_z|$.

We then bin the Fourier modes in the two-dimensional
$(k_\perp,k_\parallel)$ plane and define the anisotropic
three-dimensional cross-correlation coefficient as
\begin{equation}
r^{\rm 3D}(k_\perp,k_\parallel)
=
\frac{
\displaystyle
\sum_{\mathbf{k}\in b}
{\rm Re}
\left[
\widetilde{\delta}_{\mathrm{Ly}\alpha}^{\rm 3D}(\mathbf{k})
\widetilde{\delta}_{e}^{\rm 3D\,*}(\mathbf{k})
\right]
}{
\sqrt{
\left[
\displaystyle
\sum_{\mathbf{k}\in b}
\left|
\widetilde{\delta}_{\mathrm{Ly}\alpha}^{\rm 3D}(\mathbf{k})
\right|^2
\right]
\left[
\displaystyle
\sum_{\mathbf{k}\in b}
\left|
\widetilde{\delta}_{e}^{\rm 3D}(\mathbf{k})
\right|^2
\right]
}
}.
\end{equation}
Modes with positive and negative $k_z$ are combined through the
definition $k_\parallel=|k_z|$.
The projected correlation $r(k_\perp)$ in Eq.~\ref{eq:2d-cross} corresponds to the
$k_\parallel=0$ slice of this three-dimensional estimator, while
$r^{\rm 3D}(k_\perp,k_\parallel)$ retains the nonzero line-of-sight
modes.

\begin{figure*}
    \centering
    \includegraphics[width=\textwidth]{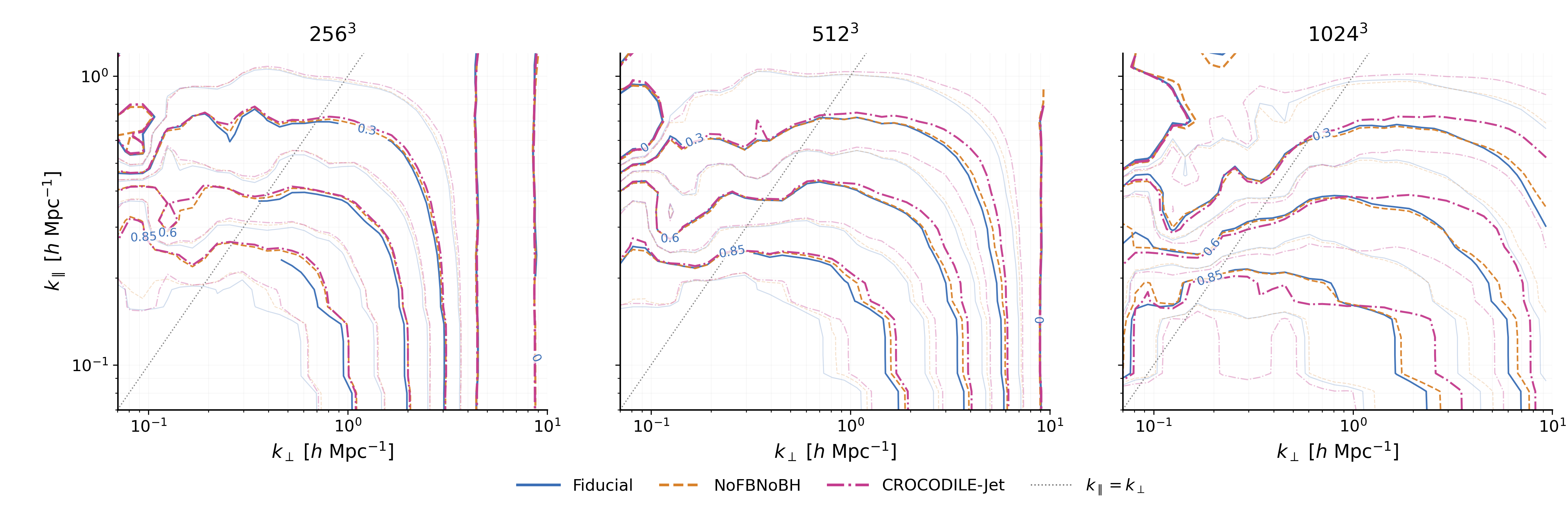}
\caption{
Anisotropic three-dimensional Ly$\alpha$--FRB dispersion-measure
cross-correlation coefficient,
$r^{\rm 3D}(k_\perp,k_\parallel)$, at $z=2.213$.
The correlation is computed from the redshift-space Ly$\alpha$
flux decrement and the local contributions to FRB DM prior to
line-of-sight projection.
The three panels correspond to resolutions of
$256^3$, $512^3$, and $1024^3$, comparing the \textit{Fiducial}
(blue solid), \textit{NoFBNoBH} (orange dashed), and \textit{CROCODILE-Jet}
(magenta dash-dotted) models.
Contours indicate constant correlation coefficients at
$r^{\rm 3D}=0$, $0.3$, $0.6$, and $0.85$, with lighter
curves showing intermediate levels.
The gray dotted line marks $k_\parallel=k_\perp$.
}
\label{fig:crosscorr_3d}
\end{figure*}

Figure~\ref{fig:crosscorr_3d} presents the anisotropic three-dimensional
Ly$\alpha$--DM cross-correlation coefficient,
$r^{\rm 3D}(k_\perp,k_\parallel)$, for the three CROCODILE runs
at different numerical resolutions.
The contour plots reveal a pronounced anisotropy in the spatial coherence
between Ly$\alpha$ absorption and the electron distribution
contributing to FRB DM. 
The correlation decreases toward larger wavenumbers $\mathbf{k}$, reflecting the progressively different
responses of the two tracers to small-scale gas structure.
However, this reduction is not isotropic: the correlation exhibits
a distinct dependence on the line-of-sight wavenumber
$k_\parallel$ relative to the transverse component $k_\perp$.
Loss of coherence shows a more rapid trend along the line-of-sight direction than along
the transverse direction. While appreciable correlation persists
toward relatively large $k_\perp$ at small $k_\parallel$,
increasing the line-of-sight wavenumber leads to a substantial
reduction in $r^{\rm 3D}$.
This anisotropic behavior is qualitatively consistent with the
different physical responses of Ly$\alpha$ absorption and FRB DM.

A particularly relevant contribution to the observed anisotropy
arises from peculiar velocities and the associated redshift-space
distortions. In our setup, the Ly$\alpha$ optical-depth field
is constructed in redshift space along the line of sight as indicated in Eq.~\ref{eq:tau}, whereas
the electron-density field contributing to FRB DM is retained in real space. The mapping between the comoving real-space coordinate
$x_\parallel$ and the redshift-space coordinate $s_\parallel$ follows:
\begin{equation}
s_\parallel
=
x_\parallel
+
\frac{v_\parallel}{aH(z)},
\label{eq:s_para}
\end{equation}
where $v_\parallel$ is the line-of-sight physical peculiar velocity,
$a$ is the scale factor, and $H(z)$ is the Hubble expansion rate.
Consequently, peculiar velocities introduce an apparent radial
displacement
$\Delta s_\parallel=v_\parallel/[aH(z)]$
between Ly$\alpha$ absorption features and their corresponding
real-space electron-density structures.
For a simple radial translation, the Fourier
transform of the Ly$\alpha$ field acquires a phase factor
$\exp(-ik_\parallel\Delta s_\parallel)$, producing a relative
phase difference
\(
\Delta\phi
\sim
k_\parallel\Delta s_\parallel
=
\frac{k_\parallel v_\parallel}{aH(z)},
\)
and the corresponding contribution to the real cross-power is weighted
by $\cos(\Delta\phi)$. Thus, even for spatially associated
Ly$\alpha$ absorption and free electron structures, increasing
$k_\parallel$ can amplify the effect of their relative radial
displacements, reducing the net cross-correlation.

Furthermore, peculiar-velocity gradients introduce an additional
dependence of Ly$\alpha$ absorption on the underlying gas dynamics.
To understand how these gradients affect the apparent distribution and optical depth of the absorbing gas, we first consider how
a small spatial interval transforms from real space into redshift space.
From the real-to-redshift-space mapping introduced in
Eq.~\ref{eq:s_para}, the local coordinate transformation satisfies
\[
\frac{ds_\parallel}{dx_\parallel}
=
1+\frac{1}{aH(z)}
\frac{\partial v_\parallel}{\partial x_\parallel}.
\]
This relation describes how a comoving spatial interval is
compressed or stretched when mapped into redshift space.
For a gas element with physical neutral hydrogen number density
$n_{\rm HI}$, the corresponding column density is
$dN_{\rm HI}=n_{\rm HI}\,dl=a\,n_{\rm HI}\,dx_\parallel$.
Since the absorbing column is conserved under the coordinate
transformation, its distribution per unit redshift-space
distance becomes
\begin{equation}
\frac{dN_{\rm HI}}{ds_\parallel}
=
\frac{a\,n_{\rm HI}}
{\left|
1+\frac{1}{aH(z)}
\frac{\partial v_\parallel}{\partial x_\parallel}
\right|},
\end{equation}
assuming a locally one-to-one mapping.
To connect this relation to the Ly$\alpha$ optical depth,
consider the narrow-line limit of the absorption profile
introduced in Eq.~\ref{eq:tau}.
Neglecting thermal broadening, the line profile approaches
a Dirac delta function,
$\phi(v_0-v_{\rm tot})\rightarrow
\delta_D(v_0-v_{\rm tot})$,
where $v_{\rm tot}=v_H+v_\parallel$.
Physically, each gas element then contributes absorption only
at its corresponding redshift-space velocity.
The optical depth at a given observed velocity is therefore
proportional to the neutral-hydrogen column per unit velocity
interval. Using $dv_0=aH(z)\,ds_\parallel$, we obtain
\begin{equation}
\tau_{\rm Ly\alpha}(v_0)
\propto
\frac{dN_{\rm HI}}{dv_0}
=
\frac{1}{aH(z)}
\frac{dN_{\rm HI}}{ds_\parallel}
\propto
\frac{n_{\rm HI}}
{\left|
aH(z)+
\partial v_\parallel/\partial x_\parallel
\right|},
\label{eq:dependence_N_HI}
\end{equation}
where the proportionality absorbs factors that are constant
at fixed redshift.

Eq.~\ref{eq:dependence_N_HI} illustrates that the Ly$\alpha$
optical depth depends not only on the neutral hydrogen density
but also on the local peculiar velocity gradient,
$\partial v_\parallel/\partial x_\parallel$.
Physically, coherent gravitational infall toward overdense
regions produces converging velocity flows, which compress
the absorbing gas into a narrower redshift-space interval
and can enhance the local optical depth. Conversely,
diverging flows stretch the absorption distribution along
the line of sight, reducing the optical-depth concentration
at a given observed velocity.
This compression and stretching of structures is closely
related to the classical Kaiser effect
\citep{1987MNRAS.227....1K,Hamilton:1997zq}, in which coherent
peculiar velocities introduce anisotropy into the observed
large-scale clustering. 

Additional contributions may arise from thermal broadening \citep{Weinberg:1997zx}
and the different thermodynamic and ionization responses of
Ly$\alpha$ absorption and free electrons \citep{Hui:1997dp}.
Thermal motions broaden the Ly$\alpha$ absorption profile
along the line of sight, while the neutral hydrogen abundance
depends sensitively on the local gas temperature and
photoionization rate.
For highly ionized gas in photoionization equilibrium, 
$n_{\rm HI}\propto \rho_b^2 T^{-0.7}/\Gamma_{\rm HI}$ \citep{Bolton:2004ge},
whereas $n_e$ approximately traces the ionized gas density.
Consequently, variations in temperature and ionization state
can modify Ly$\alpha$ absorption without producing
corresponding changes in the electron-density field.
Furthermore, the nonlinear transmission relation,
$F=\exp(-\tau_{\rm Ly\alpha})$, leads to saturation in
strongly absorbing regions, further differentiating the
response of the two tracers.
These effects may contribute to their imperfect coherence,
although their role in the observed anisotropy cannot
be isolated from the present measurement.

In addition to the thermal effects discussed above, astrophysical feedback can modify the spatial coherence between the two tracers by changing the gas distribution. In the right panel of Figure~\ref{fig:crosscorr_3d} for 1024$^3$, \textit{CROCODILE-Jet} run exhibits stronger correlations on small transverse scales (higher $k_\perp$) relative to the \textit{Fiducial} and \textit{NoFBNoBH} runs.
This behavior may be associated with gas redistribution and pressure smoothing induced by AGN jet feedback, along with heating of the ambient CGM/IGM.  Nevertheless, the overall differences among the feedback models remain relatively modest. To further investigate the imprints of astrophysical feedback without the nonlinear effects of the exponential transmission relation, we next consider the direct Ly$\alpha$ optical depth--DM correlation.

\subsubsection{Sensitivity to astrophysical feedback
prescriptions}
\label{sec:AstroFeedback}

Ly$\alpha$ forest observations directly measure the transmitted flux $F=e^{-A\tau}$, with the flux decrement $1-F$ representing the fraction of absorbed flux. While the decrement is bounded between zero and unity and saturates in strongly absorbing regions, the optical depth $\tau$ characterizes the underlying absorption strength without this saturation. 
Motivated by previous studies \citep{Huang:2020wvt,Zaroubi:2005xx}, we repeat the correlation analysis in Sec ~\ref{sec:rk_def},~\ref{sec:rk3d_results} using
the optical depth $\tau$ directly, replacing the transmitted-flux
decrement $1-e^{-A\tau}$ as a complementary test. 
The direct-$\tau$ construction
removes the nonlinear flux transformation discussed in the main context, while the global
mean-flux normalization factor $A$ cancels exactly in the fractional projected optical-depth fluctuation:
\(\delta_\tau^{\rm proj}(x,y)
=
\frac{A\tau^{\rm proj}(x,y)
-A\overline{\tau}^{\rm proj}}
{A\overline{\tau}^{\rm proj}}
.\)

\begin{figure*}[h]
    \centering
    \hspace*{-0.5cm}  
    \begin{minipage}[c]{0.5\textwidth}
        \centering
        \includegraphics[width=\linewidth]{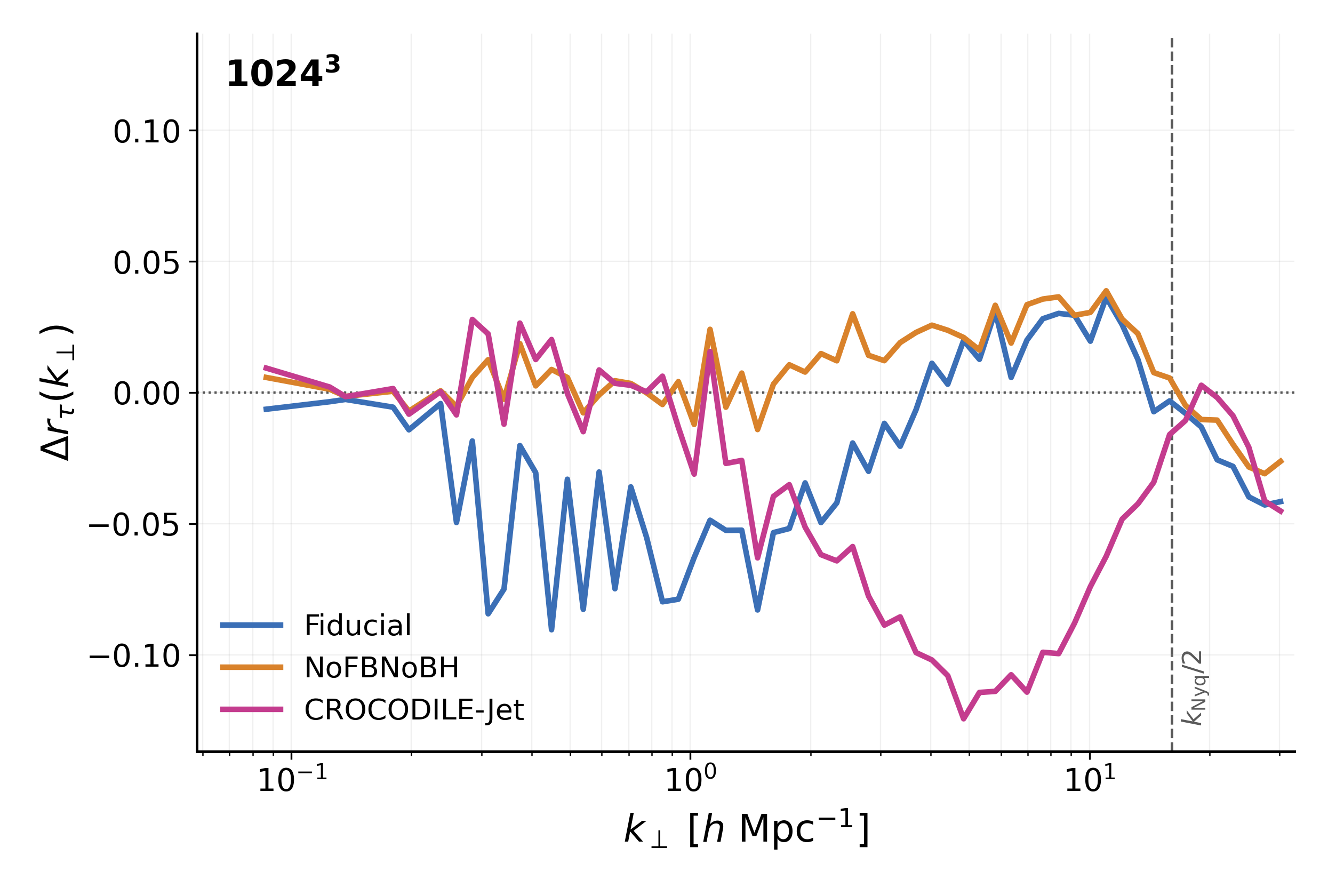}
    \end{minipage}
    \hfill
    \begin{minipage}[c]{\textwidth}
        \centering
        \includegraphics[width=\linewidth]{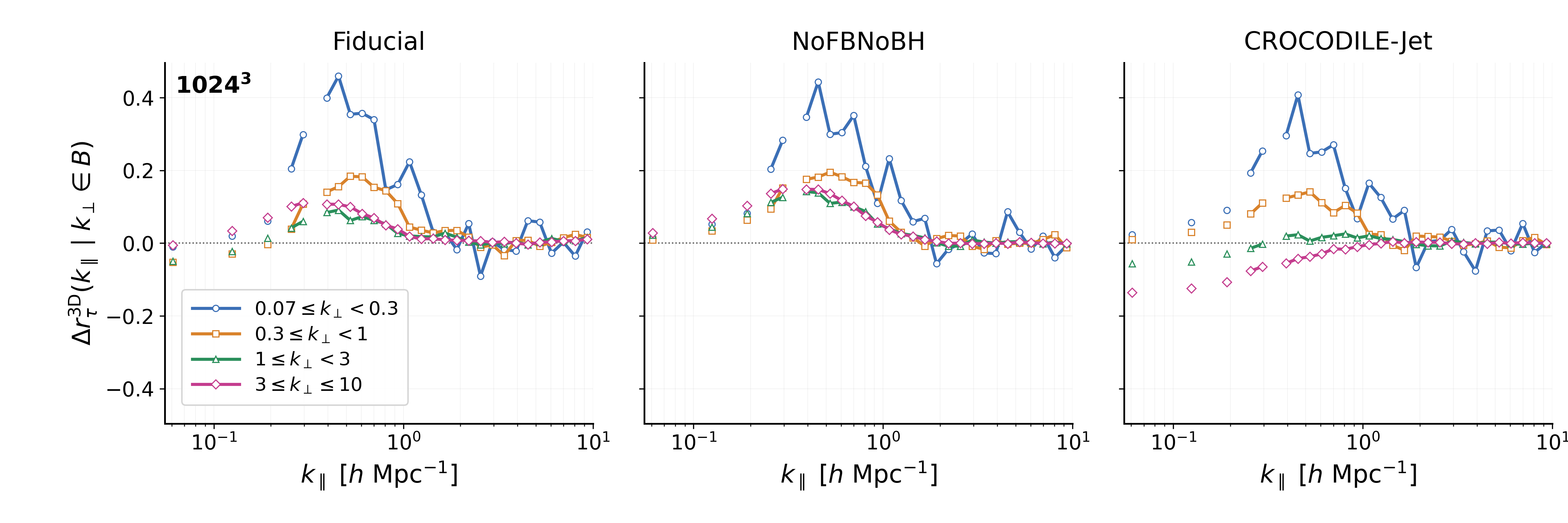}
    \end{minipage}

    \caption{
    Both panels show the difference between the correlation computed at $1024^3$
    grid resolution using direct optical depth $\tau$ and that
    obtained using the original transmitted-flux decrement
    $1-F$ in Sec~\ref{sec:cross_corr}, for the \textit{Fiducial}, \textit{NoFBNoBH}, and \textit{CROCODILE-Jet}
    simulations.
    \textit{Top:} Difference in the projected correlation
    coefficient as a function of $k_\perp$.
    \textit{Bottom:} Difference in the three-dimensional
    correlation coefficient as a function of $k_\parallel$,
    conditioned on four transverse-wavenumber intervals
    $B$: $0.07\leq k_\perp<0.3$,
    $0.3\leq k_\perp<1$,
    $1\leq k_\perp<3$, and
    $3\leq k_\perp\leq10$,
    in units of $h\,{\rm Mpc}^{-1}$.
    The conditional correlations are calculated from
    the summed cross- and auto-power contributions
    within each interval $B$.
    Positive differences indicate higher correlation
    coefficients when direct optical depth is used.
    The dotted horizontal lines indicate zero difference.
    }
    \label{fig:appendix_tau_comparison}
\end{figure*}

We quantify the difference by subtracting the original
flux-based correlation from the direct-optical-depth result at our finest grid resolution $1024^3$ case in Figure~\ref{fig:appendix_tau_comparison}, with both projected correlation comparisons $\Delta r_\tau(k_\perp)$, and three-dimensional correlation comparisons $\Delta r^{\rm 3D}_\tau(k_\parallel |k_\perp \in \rm B)$ included.

Among the three models, projected statistics $\Delta r_\tau(k_\perp)$ exhibit modest, scale-dependent
differences without a systematic enhancement.
In contrast,
the three-dimensional statistics,
$\Delta r_\tau^{\rm 3D}(k_\parallel\mid k_\perp\in B)$,
evaluated by conditioning on four transverse-wavenumber intervals
$B$: $0.07\leq k_\perp<0.3$, $0.3\leq k_\perp<1$,
$1\leq k_\perp<3$, and $3\leq k_\perp\leq10$
(in units of $h\,{\rm Mpc}^{-1}$),
show a substantial increase in the lowest transverse-wavenumber bin
($k_\perp<0.3\,h\,{\rm Mpc}^{-1}$), particularly around
$k_\parallel\sim0.3$--$0.8\,h\,{\rm Mpc}^{-1}$, with
differences reaching approximately $0.4$.
The enhancement
weakens at larger wavenumbers, suggesting that the nonlinear
flux transformation affects spatial coherence in a
scale-dependent manner, while the persistence of radial
decorrelation indicates that it is not the sole source
of the observed anisotropy.

\begin{figure*}[h]
    \centering
    \hspace*{-0.5cm}    \includegraphics[width=\textwidth]{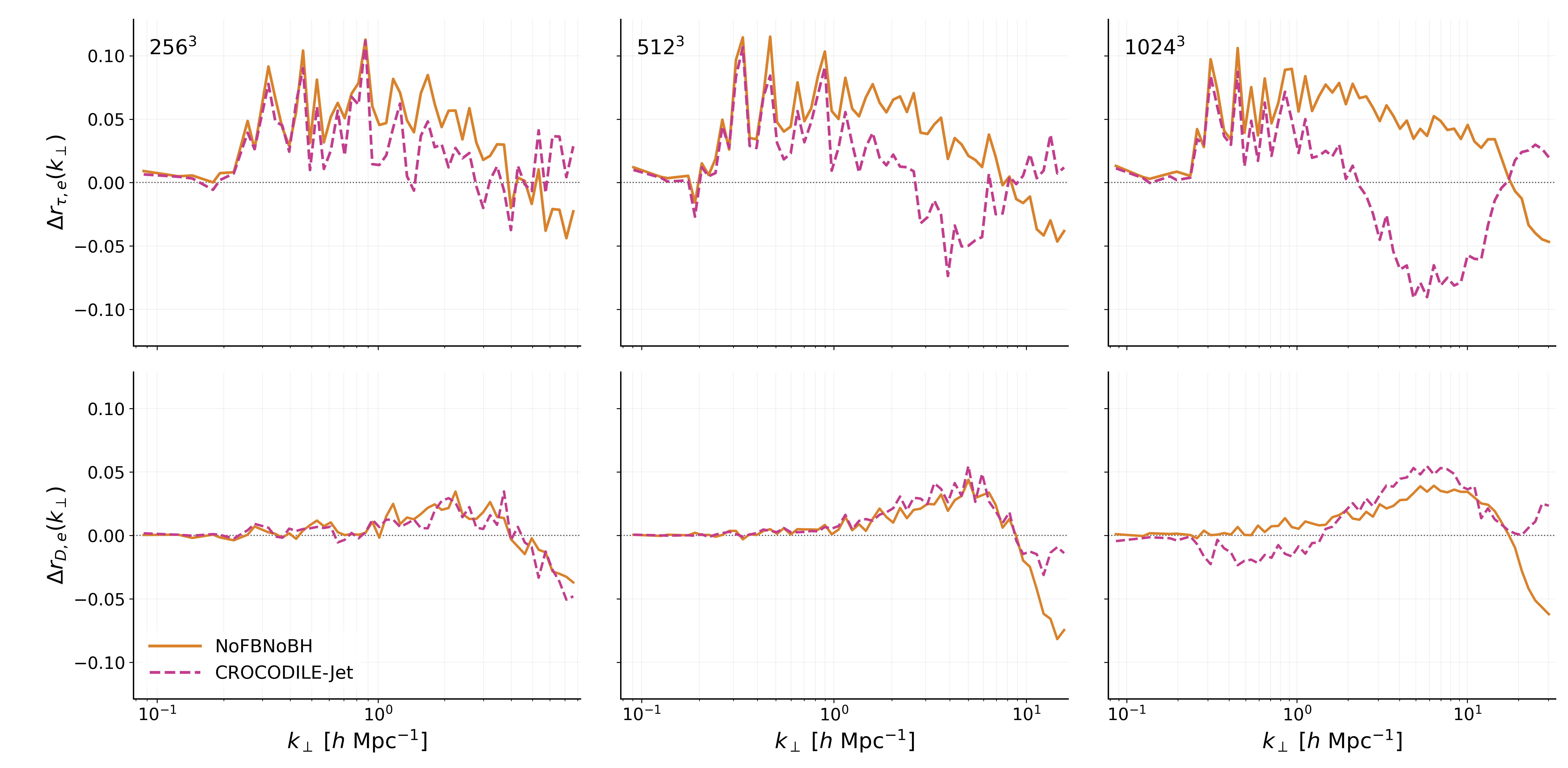}
    \caption{
    Differences in the projected Ly$\alpha$--electron cross-correlation
    coefficients between \textit{NoFBNoBH} and \textit{CROCODILE-Jet}
    relative to \textit{Fiducial}, across three grid resolutions:
    $256^3$, $512^3$, and $1024^3$ (left to right).
    The upper panels show the direct optical-depth response,
    $\Delta r_{\tau,\rm e}(k_\perp)
    =r_{\tau,\rm e}^{\rm Model}(k_\perp)-r_{\tau,\rm e}^{\rm Fid}(k_\perp)$,
    while the lower panels show the corresponding transmitted-flux
    decrement response,
    $\Delta r_{D,\rm e}(k_\perp)
    =r_{D,\rm e}^{\rm Model}(k_\perp)-r_{D,\rm e}^{\rm Fid}(k_\perp)$,
    where $D=1-F$, detailed in Figure~\ref{fig:rk}.
    The direct-$\tau$ correlations exhibit stronger model-dependent
    differences at intermediate transverse wavenumbers,
    whereas the flux-decrement correlations remain comparatively
    insensitive over the same scales.
    The horizontal dotted lines indicate zero difference.
    }
    \label{fig:feedback_mapping_differences}
\end{figure*}

More interestingly, the direct-$\tau$ correlation reveals stronger sensitivity to differences among the baryonic models, which adopt distinct astrophysical feedback prescriptions. Figure~\ref{fig:feedback_mapping_differences} compares the projected correlation responses of \textit{NoFBNoBH} and \textit{CROCODILE-Jet} relative to \textit{Fiducial} in this correlation analysis, defined as
$\Delta r_{\tau,\rm e}(k_\perp)
=r_{\tau,\rm e}^{\rm Model}(k_\perp)-r_{\tau,\rm e}^{\rm Fid}(k_\perp)$. Focusing on the $512^3$ and $1024^3$ resolution cases, we consider the conservative range $k_\perp<k_{\rm Nyq}/2$, corresponding to approximately $8$ and $16\,h\,\mathrm{Mpc}^{-1}$, respectively. At intermediate scales, $0.3\lesssim k_\perp\lesssim2\,h\,\mathrm{Mpc}^{-1}$, the direct-$\tau$ correlations exhibit positive differences reaching approximately $0.05$--$0.10$, whereas the corresponding flux-decrement responses remain considerably smaller.
At higher $k_\perp$, the direct-$\tau$ responses become more model-dependent: \textit{NoFBNoBH} remains predominantly positive over a broader range, while \textit{CROCODILE-Jet} develops negative excursions, with noticeable resolution dependence. This qualitative distinction persists across the grid resolutions, indicating that the nonlinear transformation from optical depth to transmitted flux suppresses part of the model-dependent sensitivity retained by the optical-depth correlation.

Notice that the narrow fluctuations in $\Delta r_{\tau,\rm e}(k_\perp)$ at low $k_\perp$ in Figure~\ref{fig:feedback_mapping_differences} are primarily associated with the \textit{Fiducial} model reference correlation, whose sensitivity to extreme projected optical-depth sight-lines is potentially amplified by the limited number of independent Fourier modes on these scales.
We apply percentile-based upper-tail clipping to the highest 0.1$\%$ and 1\% of projected optical-depth values, which would correspond to omitting dense absorbers such as DLAs. Figure~\ref{fig:tau_tail_clip}  in the Appendix shows that clipping substantially increases the \textit{Fiducial} correlation and weakens several narrow fluctuations, whereas \textit{NoFBNoBH} and \textit{CROCODILE-Jet} exhibit much smaller responses. As shown in Figure~\ref{fig:tau_tail_power} of the Appendix, this behavior arises from stronger suppression of the \textit{Fiducial} optical-depth auto-power, $P_{\tau\tau}$, relative to its cross-power with electrons, $P_{\tau e}$, thereby increasing the correlation.

\begin{figure*}[h]
    \centering
    \hspace*{-1.9cm}
    \includegraphics[width=1.1\textwidth]{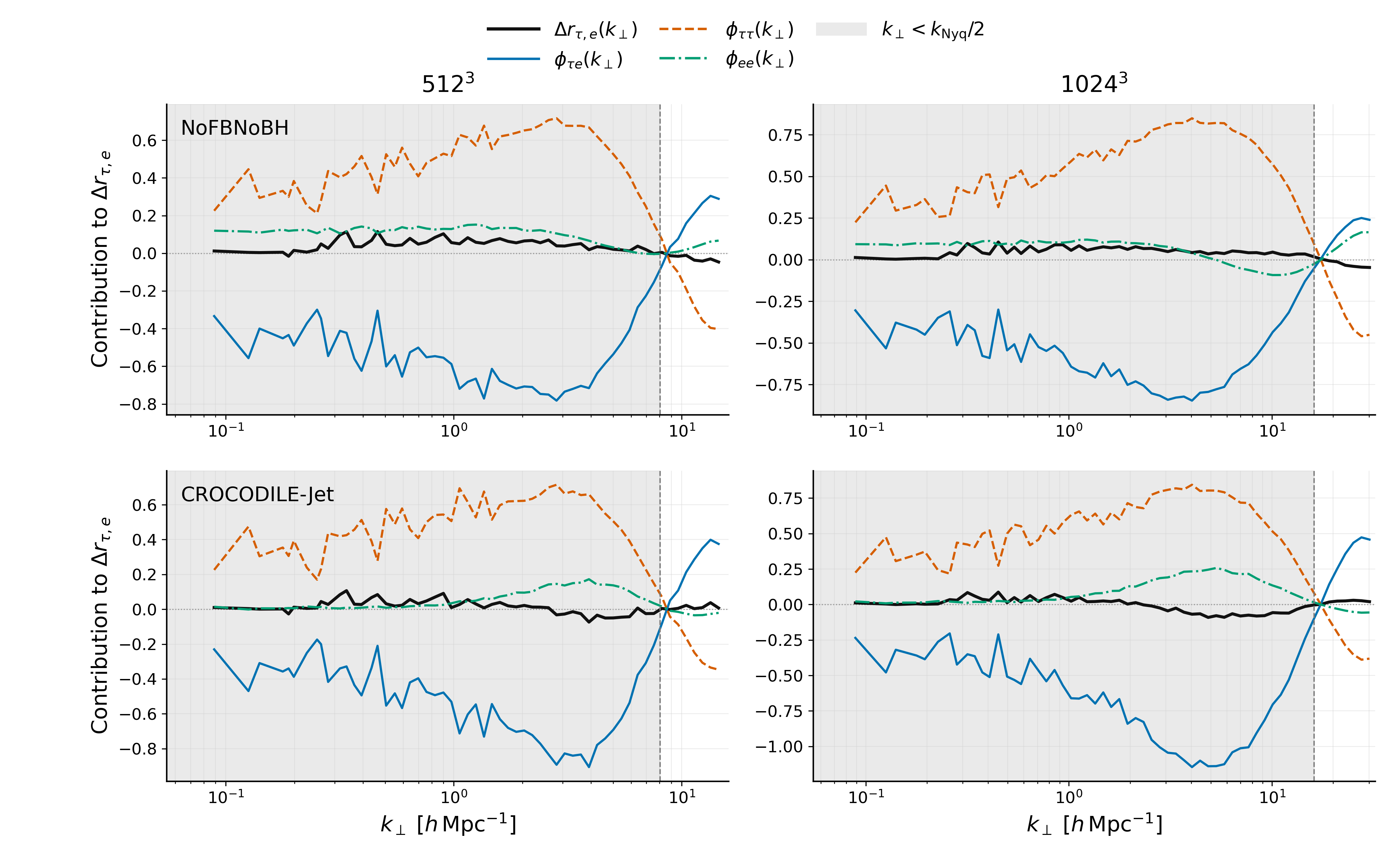}
    \caption{
    Three-factor Shapley decomposition of the direct optical-depth
    Ly$\alpha$--electron correlation response,
    $\Delta r_{\tau,e}(k_\perp)$,
    for \textit{NoFBNoBH} (upper panels) and
    \textit{CROCODILE-Jet} (lower panels), relative to
    \textit{Fiducial}.
    Columns correspond to $512^3$, and $1024^3$
    grid resolutions.
    The black curves show the measured correlation differences,
    while the blue, orange, and green curves represent the
    Shapley contributions from the cross-power
    ($\phi_{\tau e}$), optical-depth auto-power
    ($\phi_{\tau\tau}$), and electron auto-power
    ($\phi_{ee}$), respectively. The shaded regions indicate the conservative numerical range, $k_\perp<k_{\rm Nyq}/2$, marked by vertical dashed lines,
    all curves extend to the Nyquist wavenumber, $k_{\rm Nyq}$.
    }
    \label{fig:shapley_tau}
\end{figure*}

To investigate the origin of the enhanced model sensitivity
in the direct-$\tau$ treatment, we perform a three-factor
Shapley decomposition of the correlation response,
$\Delta r_{\tau,e}$.
By averaging over all six possible orderings of changes in
$P_{\tau,e}$, $P_{\tau,\tau}$, and $P_{e,e}$,
the response is decomposed exactly as an algebraic decomposition of a normalized statistic:
\begin{equation}
\Delta r_{\tau,e}(k_\perp)
=
\phi_{\tau e}(k_\perp)
+
\phi_{\tau\tau}(k_\perp)
+
\phi_{ee}(k_\perp).
\end{equation}
where the three terms quantify the respective contributions from the cross-power, optical-depth auto-power, and electron auto-power to the total correlation response.
As shown in Figure~\ref{fig:shapley_tau},
both model comparisons exhibit large, opposing contributions from the cross-power ($\phi_{\tau e}<0$) and optical-depth auto-power ($\phi_{\tau\tau}>0$), which largely cancel across a broad range of transverse wavenumbers. The electron auto-power \(\phi_{ee}\) provides a smaller, generally positive contribution. While the net response remains predominantly positive for \textit{NoFBNoBH}, \textit{CROCODILE-Jet} develops a negative response at $k_\perp\gtrsim3\,h\,\mathrm{Mpc}^{-1}$, particularly at $1024^3$. This scale-dependent behavior suggests that different baryonic prescriptions modify the spatial coherence between neutral-hydrogen absorption and free electrons in distinct ways, with the resulting correlation response reflecting the combined changes in the cross- and auto-power spectra rather than the cross-power alone.

Examining the individual contributions, we find that the cross-power ($\phi_{\tau e}<0$) and optical-depth auto-power ($\phi_{\tau\tau}>0$) contributions largely oppose each other across much of the computationally conservative range, $k_\perp<k_{\rm Nyq}/2$. Their magnitudes increase toward $k_\perp\sim2$--$5 \,h\,\mathrm{Mpc}^{-1}$, resulting in substantial cancellation in the normalized correlation response. In contrast, the electron auto-power contribution, $\phi_{ee}$, exhibits distinct scale-dependent behavior between the two models. For \textit{NoFBNoBH}, it remains positive at intermediate scales but decreases toward higher $k_\perp$, becoming negative over part of the smaller-scale range at $1024^3$. For \textit{CROCODILE-Jet}, it exhibits a broader positive enhancement for both resolutions.

\begin{figure*}[t]
    \centering
    \includegraphics[width=\textwidth]{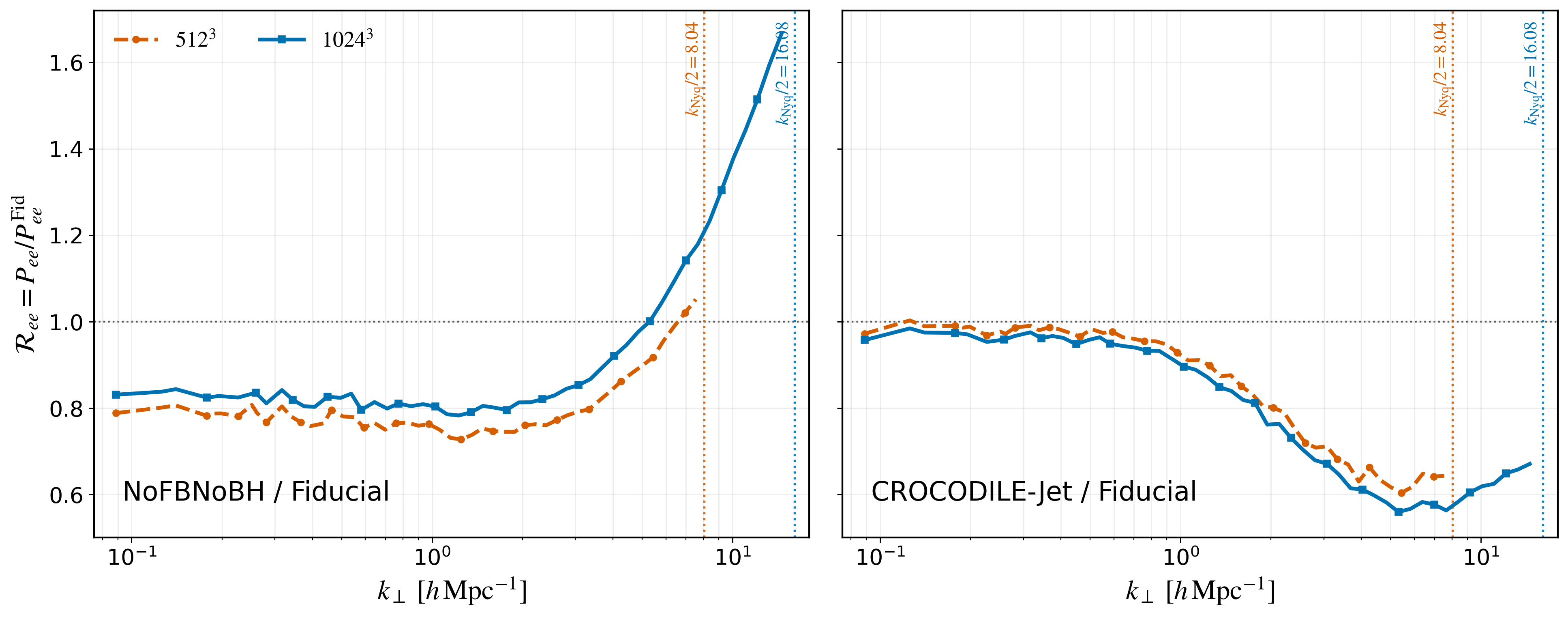}
    \caption{
    Projected electron auto-power spectrum ratios,
    $\mathcal{R}_{ee}(k_\perp)
    =P_{ee}(k_\perp)/ P_{ee}^{\rm Fid}(k_\perp)$,
    for \textit{NoFBNoBH} (left) and \textit{CROCODILE-Jet}
    (right), relative to \textit{Fiducial}.
    Orange and blue curves correspond to the $512^3$ and
    $1024^3$ grid resolutions, respectively.
    The vertical dotted lines indicate the conservative
    half-Nyquist limits, $k_{\rm Nyq}/2$, for each resolution, the horizontal dotted line marks unity.
    }
    \label{fig:electron_power_ratio}
\end{figure*}

Electron auto-power, \(P_{ee}(k_\perp)
\) characterizes the clustering of projected electron-density fluctuations and is sensitive to the spatial distribution of ionized gas. 
In Figure~\ref{fig:electron_power_ratio}, we measure projected electron auto-power spectrum ratios, a direct measurement of differences in the clustering amplitude of projected electron-density fluctuations $\mathcal{R}_{ee}(k_\perp)$ for \textit{NoFBNoBH} and \textit{CROCODILE-Jet}, relative to \textit{Fiducial}. 
For \textit{NoFBNoBH}, the electron power is suppressed by approximately $15$--$25\%$ at $k_\perp\lesssim2\,h\,\mathrm{Mpc}^{-1}$, but increases toward smaller scales, approaching and eventually exceeding the \textit{Fiducial} power at higher $k_\perp$. In contrast, \textit{CROCODILE-Jet} exhibits nearly identical electron power at large scales ($k_\perp\lesssim0.5\,h\,\mathrm{Mpc}^{-1}$), followed by progressively stronger suppression, reaching approximately $25$--$40\%$ at $k_\perp\sim3$--$8\,h\,\mathrm{Mpc}^{-1}$. These distinct scale-dependent trends are qualitatively consistent between the $512^3$ and $1024^3$ resolutions, although amplitude differences remain, particularly at higher wavenumbers. These differences are particularly relevant to the role of astrophysical feedback in redistributing baryons between halos and the surrounding cosmic web, where SN and AGN feedback heat and transport gas into more extended environments, modifying the spatial clustering of ionized baryons \citep{2022ApJS..262....9O,Zhang:2025lld}, the suppressed electron power in \textit{CROCODILE-Jet}, as shown in Figure~\ref{fig:electron_power_ratio}, is qualitatively consistent with a more spatially extended or smoother ionized-gas distribution relative to \textit{Fiducial}. However, the accompanying reduction in the direct-$\tau$ correlation at smaller scales indicates that electron clustering alone does not determine the correlation response. Since Ly$\alpha$ optical depth depends sensitively on gas density, temperature, and ionization state, feedback can also modify the spatial relationship between neutral-hydrogen absorption and free electrons. The combined behavior, therefore, suggests that the adopted baryonic prescriptions affect both electron clustering and its spatial coherence with neutral-hydrogen-bearing structures. Feedback-driven gas redistribution and associated thermodynamic and ionization changes provide plausible physical explanations.

An apparent tension arises between the flux-decrement and direct-optical-depth results for \textit{CROCODILE-Jet}. In the anisotropic flux-decrement correlation presented in Figure~\ref{fig:crosscorr_3d}, \textit{CROCODILE-Jet} retains stronger coherence toward higher $k_\perp$ at fixed $k_\parallel$ than \textit{Fiducial} and \textit{NoFBNoBH} at $1024^3$ resolution. In the direct-$\tau$ correlation, however, it shows a deficit relative to \textit{Fiducial} at $k_\perp \sim 3$--$10\,h\,{\rm Mpc^{-1}}$ in the upper panel of Figure~\ref{fig:feedback_mapping_differences}. 
The two results are consistent once the choice of Ly$\alpha$ tracer is taken into account. 
The projected flux-decrement response (Figure~\ref{fig:feedback_mapping_differences}, lower panels) exhibits a modest positive excess of $\Delta r_{D,e}\approx 0.05$ for \textit{CROCODILE-Jet}, consistent with the enhanced transverse coherence observed in Figure~\ref{fig:crosscorr_3d}.
The nonlinear transmission relation, $F=e^{-A\tau}$, suppresses the relative contribution of strong optical-depth fluctuations through absorption saturation, whereas the direct-$\tau$ correlation retains their full amplitude. As shown in Figure~\ref{fig:appendix_tau_comparison}, the impact of this nonlinear mapping differs among the feedback models, with \textit{CROCODILE-Jet} exhibiting a greater reduction in correlation than \textit{Fiducial} when the flux decrement is replaced by direct optical depth over the same range of $k_\perp$. One plausible interpretation is that jet-driven heating, gas redistribution, and pressure smoothing, as suggested by the suppression of small-scale electron clustering (Figure~\ref{fig:electron_power_ratio}), may improve the spatial coherence of free electrons with moderately absorbing gas. At the same time, these processes may reduce their coherence with denser absorbing structures, whose contributions are more prominently retained in the direct-$\tau$ statistic, consistent with the negative cross-power contribution identified by the Shapley decomposition in Figure~\ref{fig:shapley_tau}. The same feedback prescription may therefore enhance or reduce the Ly$\alpha$--DM correlation depending on the absorption regimes emphasized by the choice of tracer. Nevertheless, the relevant differences remain modest ($|\Delta r|\lesssim 0.1$) and exhibit noticeable resolution dependence between $512^3$ and $1024^3$, warranting caution in their physical interpretation.

\section{Summary and Discussion}
\label{sec:discussion}

In this work, we investigate the statistical properties and spatial
correlation of Ly$\alpha$ absorption and FRB dispersion measure
at $z=2.213$, using the \textit{Fiducial}, \textit{NoFBNoBH}, and \textit{CROCODILE-Jet}
cosmological hydrodynamical simulations at multiple resolutions. The FRB DM statistics are first characterized through
the PDF and two-dimensional power spectrum of the projected
DM field, followed by
the Ly$\alpha$ transmitted-flux PDF and velocity-space
power spectrum, including its dimensionless form,
$kP_{\rm 1D}(k)/\pi$.
The spatial coherence between the two tracers is then
quantified through the projected Ly$\alpha$--DM
cross-correlation coefficient, $r(k_\perp)$, and its
anisotropic three-dimensional counterpart,
$r^{\rm 3D}(k_\perp,k_\parallel)$.
In addition to the conventional Ly$\alpha$ flux-decrement correlation, we investigated the direct-optical-depth representation and its sensitivity to different astrophysical feedback prescriptions.

One of the central results of this work is the characterization of
the spatial coherence between Ly$\alpha$ absorption and FRB DM
through their projected and anisotropic three-dimensional
cross-correlations presented in Sec~\ref{sec:cross_corr}. These two measurements are directly
connected: line-of-sight projection selects the zero radial
Fourier mode, such that
$r(k_\perp)=r^{\rm 3D}(k_\perp,k_\parallel=0)$
for consistent field definitions and transverse binning.
The projected correlation in Figure~\ref{fig:rk} therefore measures the coherence
of the integrated absorption and electron columns across
transverse scales, whereas the three-dimensional statistic in Figure~\ref{fig:crosscorr_3d}
retains additional information about their relative radial
structure.

The strong correlation indicated in both Figure~\ref{fig:rk} and Figure~\ref{fig:crosscorr_3d} on large scales suggests that
Ly$\alpha$ absorption and free electrons trace a common
underlying matter distribution, where gravitational
clustering governs the broad spatial structure of the
intergalactic medium. 
Toward smaller scales, the declining
correlation indicates an increasingly complex relationship
between the two tracers, reflecting their different responses
to gas density, temperature, ionization state, and nonlinear
baryonic processes. The anisotropy observed in
$r^{\rm 3D}(k_\perp,k_\parallel)$ provides further evidence
that their spatial coherence depends on the line-of-sight
structure. As discussed in Sec~\ref{sec:rk3d_results}, peculiar-velocity-induced
redshift-space distortions can modify the apparent positions
and optical depths of Ly$\alpha$ absorption features relative
to the real-space electron distribution, while thermal
broadening and nonlinear absorption may introduce additional
differences. 

On the numerical side, the projected Ly$\alpha$--DM cross-correlation also exhibits
a pronounced dependence on numerical resolution as shown in Sec.~\ref{sec:rk_def}. Notably, the shift approximately tracks the grid Nyquist scale, suggesting that the transition to
negative correlation is influenced by numerical resolution
rather than representing a converged physical scale.
The comparatively small differences among the CROCODILE
models further indicate that resolution effects dominate
the measured zero-crossing behavior. Consequently,
the large-scale correlation is more robustly characterized,
whereas the small-scale anticorrelation should not be
interpreted as a physical signature of baryonic feedback
without further convergence tests.

A second key finding of this work, presented in Section~\ref{sec:AstroFeedback}, is the sensitivity of the Ly$\alpha$--FRB DM cross-correlation and electron clustering to astrophysical feedback
prescriptions at cosmic noon, highlighting the role of astrophysical feedback in shaping the spatial distribution of ionized gas. While differences among the three models remain relatively modest in the transmitted-flux decrement correlation, they become more pronounced in the direct-optical-depth representation, accompanied by distinct scale-dependent changes in electron clustering. 
This is particularly relevant to the broader question of how astrophysical feedback redistributes baryons between galaxies, their surrounding halos, and the diffuse cosmic web \citep{Connor:2024mjg}. A natural connection is provided by \citet{Sharma:2025lgt}, who modeled the feedback-dependent three-dimensional electron power spectrum, $P_{ee}(k,z)$, and linked it to the sightline-to-sightline variance of FRB dispersion measures. More recently, \citet{Sharma:2026xbg} measured FRB DM cross-correlations with large-scale-structure and hot-gas tracers, including galaxies, the thermal Sunyaev--Zel'dovich effect, and soft X-ray emission, at $z\lesssim1.5$, demonstrating their sensitivity to baryonic feedback.
Our analysis provides a complementary perspective at cosmic noon ($z=2.213$), near the peak of cosmic star formation and substantial black-hole growth. As detailed in Section~\ref{sec:AstroFeedback}, the projected cross-correlation analysis shows that, at $k_\perp\sim0.3$--$2\,h\,\mathrm{Mpc}^{-1}$, the enhanced model dependence of the direct-$\tau$ correlation indicates changes in the spatial coherence between neutral-hydrogen absorption and free electrons. Toward smaller scales, $k_\perp\sim2$--$8\,h\,\mathrm{Mpc}^{-1}$, the suppression of electron clustering in \textit{CROCODILE-Jet}, accompanied by a reduced direct-$\tau$ correlation relative to \textit{Fiducial}, suggests changes in both the ionized-gas distribution and its relationship with neutral-hydrogen-bearing structures. These signatures are qualitatively consistent with feedback-driven gas redistribution in halo and circumgalactic environments, although changes in gas thermodynamics and ionization may also contribute. At $k_\perp\gtrsim8\,h\,\mathrm{Mpc}^{-1}$, increasing resolution sensitivity limits further physical interpretation.

As a future study direction, a more systematic investigation could be carried out using the recently introduced CAMELS-CROCODILE simulation suite \citep{Nagamine:2026wqk}. Building upon the CAMELS (Cosmology and Astrophysics with MachinE Learning Simulations) project \citep{CAMELS:2020cof}, this suite enables systematic exploration of a broad range of cosmological and astrophysical parameters. Controlled variations of SN and AGN feedback, together with numerical convergence tests, would help isolate their respective contributions to the cross-correlation and assess its potential as a probe of baryonic physics and astrophysical feedback.

\section*{Acknowledgments}

We thank Francisco Villaescusa-Navarro, Shy Genel and Atsushi J. Nishizawa for helpful comments. This work used computational resources provided by the SQUID at the D3 Center of the University of Osaka, through the HPCI System Research Project (Project IDs: hp240141, hp250119, hp260040). 
KN acknowledges support from JSPS KAKENHI grant 24H00002, 24H00241, JP25K01032, and the JSPS International Leading Research (ILR) project, JP22K21349. 
KN also acknowledges support from the Kavli IPMU, the World Premier Research Center Initiative (WPI), UTIAS, and the University of Tokyo. 
YO acknowledges support from the Graduate School of Science at the University of Osaka.

\paragraph{Software}
The authors used Claude (Anthropic) to assist with English writing, code refinement, figure preparation, and verification of data analysis. All AI-assisted work was reviewed by the authors.

\appendix

\counterwithin{figure}{section}
\counterwithin{table}{section}

\section{Projected Cross-Correlation grid resolution Dependence}
To illustrate the resolution dependence of the zero-crossing scale discussed in Section~\ref{sec:rk_def}. We include Table~\ref{tab:kzero-resolution}, which summarizes the measured zero-crossing scales, $k_0$,
for the native fields with and without mean-flux
normalization, together with the results of the
block-averaging tests.

\begin{table*}[h]
\centering

\small
\begin{tabular}{lrrrrr}
\toprule
Case
& $N_{\rm eff}$
& $k_{\rm Nyq}/2$
& $k_0^{\rm Fid}$
& $k_0^{\rm \textit{NoFBNoBH}}$
& $k_0^{\rm \textit{CROCODILE-Jet}}$ \\
\midrule
Native, standard normalization-rescaled
    & 256  & 4.02  & 4.51  & 4.43  & 4.50 \\
    & 512  & 8.04  & 8.48  & 8.55  & 8.55 \\
    & 1024 & 16.08 & 17.51 & 17.52 & 17.58 \\
\addlinespace
Native, no normalization on $A$
    & 256  & 4.02  & 4.34  & 4.29  & 4.38 \\
    & 512  & 8.04  & 8.53  & 8.56  & 8.57 \\
    & 1024 & 16.08 & 17.46 & 17.51 & 17.55 \\
\addlinespace
512 $\to$ 256
    & 256 & 4.02 & --- & --- & --- \\
512 $\to$ 128
    & 128 & 2.01 & --- & --- & --- \\
1024 $\to$ 512
    & 512 & 8.04 & ---$^{\dagger}$ & ---$^{\dagger}$ & --- \\
1024 $\to$ 256
    & 256 & 4.02 & --- & --- & --- \\
1024 $\to$ 128
    & 128 & 2.01 & --- & --- & --- \\
\bottomrule

\end{tabular}

\caption{Zero-crossing scale $k_0$ of $r(k_\perp)$ for native and
block-averaged Ly$\alpha$ flux fields. Native fields, for which the
nonlinear flux mapping is evaluated on the grid, cross zero near
$k_{\rm Nyq}/2=\pi N_{\rm eff}/(2L)$ regardless of the physics run or
mean-flux normalization; fields computed at high resolution and
block-averaged afterward show no crossing within the axial Nyquist
frequency.
$M\!\to\!N$: Ly$\alpha$ flux and DM fields computed at $M^2$ and
block-averaged to $N^2$, with fixed $A$. Dashes indicate no zero
crossing within the axial
$k_{\rm Nyq}=\pi N_{\rm eff}/L$.
$\dagger$ A sign change occurs only in the incomplete corner-mode
region beyond the axial $k_{\rm Nyq}$.}
\label{tab:kzero-resolution}
\end{table*}

\section{Sensitivity to the High-Optical-Depth Tail}
\begin{figure*}[t]
    \centering
    \includegraphics[width=\textwidth]{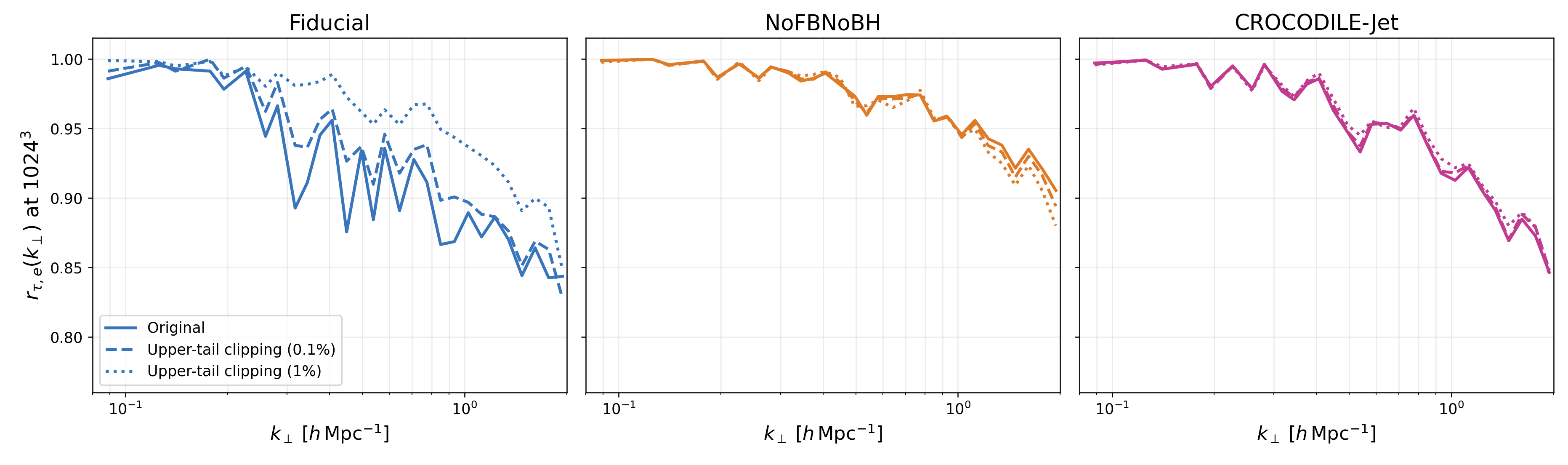}
    \caption{
    Sensitivity of the projected direct-optical-depth Ly$\alpha$--electron
    correlation coefficient, $r_{\tau,e}(k_\perp)$, to the high-optical-depth
    tail at $1024^3$ grid resolution.
    Panels show the \textit{Fiducial} (left), \textit{NoFBNoBH} (middle),
    and \textit{CROCODILE-Jet} (right) models.
    Solid curves represent the original correlations, dashed and
    dotted curves correspond to upper-tail clipping of the highest
    0.1\% and 1\% of projected optical-depth values, respectively.
    The \textit{Fiducial} model exhibits a stronger response, with
    several narrow fluctuations reduced by clipping, whereas
    \textit{NoFBNoBH} and \textit{CROCODILE-Jet} remain comparatively
    insensitive.
    }
    \label{fig:tau_tail_clip}
\end{figure*}

\begin{figure*}[t]
    \centering
    \includegraphics[width=\textwidth]{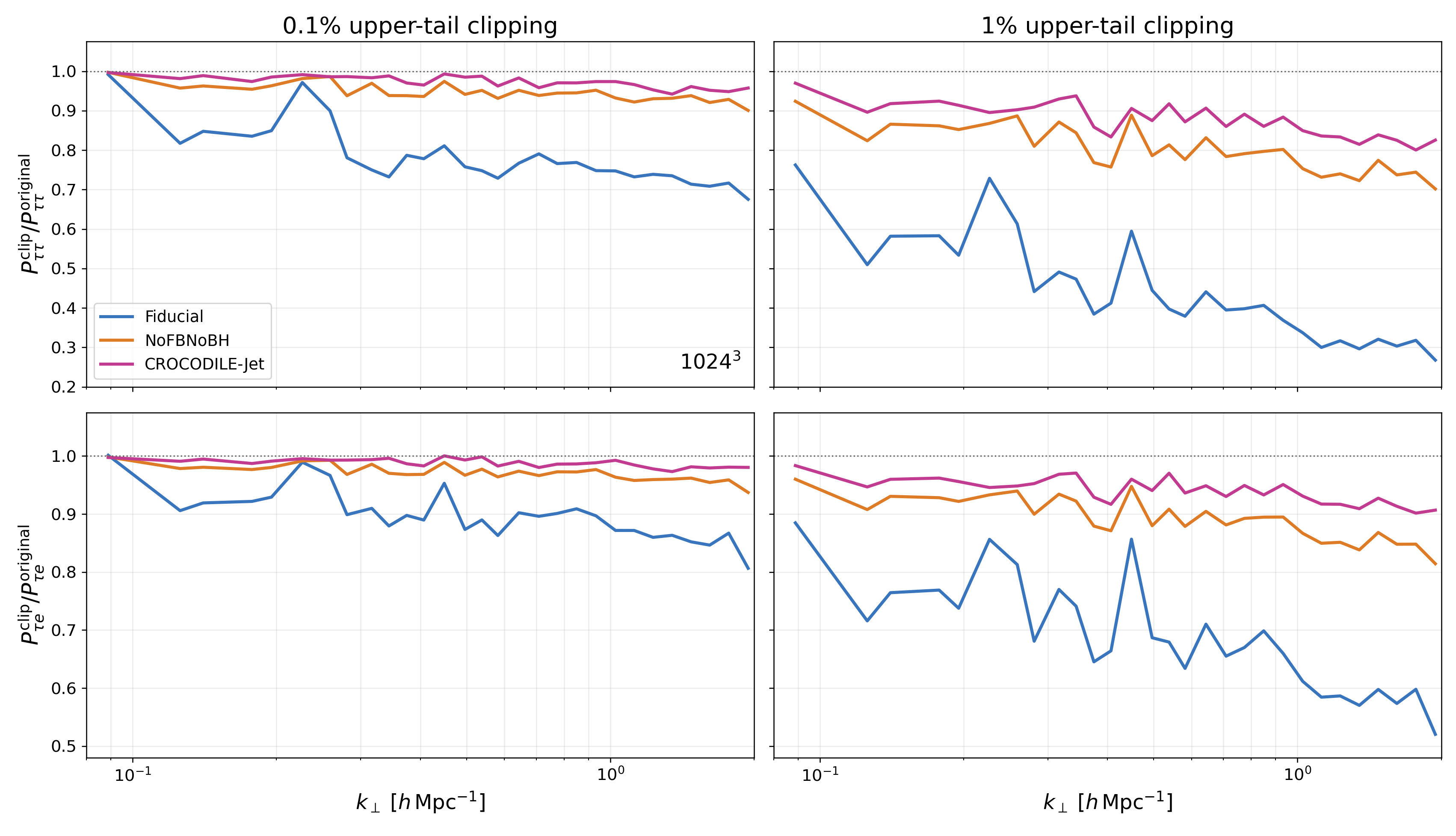}
    \caption{
    Response of the projected direct-optical-depth power spectra
    to upper-tail clipping at $1024^3$ grid resolution.
    The left and right columns correspond to clipping the highest
    0.1\% and 1\% of projected optical-depth values, respectively.
    The upper and lower panels show the ratios of the optical-depth
    auto-power, $P_{\tau\tau}^{\rm clip}/P_{\tau\tau}^{\rm original}$,
    and optical-depth--electron cross-power,
    $P_{\tau e}^{\rm clip}/P_{\tau e}^{\rm original}$,
    for the \textit{Fiducial}, \textit{NoFBNoBH}, and
    \textit{CROCODILE-Jet} models.
    }
    \label{fig:tau_tail_power}
\end{figure*}

For completeness, we present the upper-tail clipping tests
discussed in Section~\ref{sec:AstroFeedback}, examining the Ly$\alpha$ optical depth--DM correlation coefficient, $r_{\tau,e}(k_\perp)$ before and after upper-tail clipping of the highest $0.1\%$ and $1\%$ of projected optical-depth values at the finest grid resolution, $1024^3$, as shown in Figure~\ref{fig:tau_tail_clip}. Figure~\ref{fig:tau_tail_power} further presents the corresponding ratios of the clipped-to-original optical-depth auto-power, $P_{\tau\tau}$, and optical-depth--electron
cross-power, $P_{\tau e}$, illustrating the different
responses of these two power spectra to upper-tail clipping
across the three feedback models.

\hspace{2cm}


\bibliographystyle{apsrev4-1}
\bibliography{references}



\end{document}